\documentclass[journal]{IEEEtran}
\usepackage{stfloats}
\usepackage{amsmath,amssymb,graphicx,epsfig,fancyhdr,amsthm,epstopdf}
\usepackage{cite}
\usepackage{amsmath,amssymb,amsfonts,amsthm,bm}
\usepackage{algorithm}
\usepackage{algorithmic}
\usepackage{graphicx}
\usepackage{textcomp}
\usepackage{xcolor}
\usepackage{subfigure}
\usepackage{caption, tabularx}
\usepackage{amsmath}
\usepackage{array}
\usepackage{booktabs}
\usepackage{placeins}
\usepackage{cuted}
\usepackage{diagbox}
\usepackage{makecell} 
\usepackage{tabularx}
\usepackage{multirow}
\usepackage{rotating}
\usepackage{xcolor}
\newcolumntype{L}[1]{>{\hsize=#1\hsize\raggedright\arraybackslash}X}

\usepackage{graphicx} 
\def\BibTeX{{\rm B\kern-.05em{\sc i\kern-.025em b}\kern-.08em
		T\kern-.1667em\lower.7ex\hbox{E}\kern-.125emX}}

\newtheorem{lem}{Lemma}
\newtheorem{rem}{Remark}

\begin{document}

\title{
SLNR-Based Distributed DRL Beamforming \\ for Multi-Cell Interference Mitigation 
}

\author{Madan Dahal,~\IEEEmembership{Student~Member,~IEEE,} and ~Mojtaba~Vaezi,~\IEEEmembership{Senior~Member,~IEEE} 

\vspace{-.1cm}

 \thanks{This work was supported by the U.S. National Science Foundation under Grant CNS-2239524.
    The authors are with the Department of Electrical and Computer Engineering, Villanova University, Villanova, PA, USA (E-mail:\{mdahal,
    mvaezi\}@villanova.edu).
    }%
}

	\maketitle

    
\begin{abstract}
A deep reinforcement learning (DRL)-based framework for interference mitigation in multi-cell cellular networks through joint local channel estimation, beamforming design, and power allocation is proposed. Unlike conventional methods that typically  require perfect, global channel state information (CSI) or rely on outdated CSI estimates, the proposed approach exploits only the received uplink pilot signals to exploit the beamforming structure. It jointly estimates downlink CSI, transmit beamforming, and power allocation to maximize the overall sum-rate during training.
Downlink CSI is estimated using uplink pilots in both orthogonal and pilot contamination scenarios.
While most existing DRL-based methods use the signal-to-interference-plus-noise ratio (SINR)-based reward, which requires global CSI, the proposed method adopts a signal-to-leakage-plus-noise ratio (SLNR)-based reward, which depends solely on locally available information at each base station. This SLNR-based design enables fully distributed learning without requiring inter-cell signaling.
Simulation results show that the proposed algorithm achieves performance close to state-of-the-art SINR-based methods that assume perfect and global CSI, while significantly outperforming existing learning-based approaches in terms of sum-rate.

\end{abstract}

\begin{IEEEkeywords}
DRL, SLNR, beamforming, interference mitigation, CSI estimation, power allocation, pilot contamination.
\end{IEEEkeywords}

\section{Introduction} \label{sec:intro}


Multi-cell cellular networks are inherently interference-limited, as the performance of each cell is coupled with that of neighboring cells \cite{jaramillo2014coordinated}. One common approach to address inter-cell interference is coordinated beamforming, where beamformers across multiple base stations (BSs) are jointly designed using optimization-based methods \cite{jaramillo2014coordinated,shi2011iteratively,shen2018fractional}. Specifically, \cite{shi2011iteratively} addresses weighted sum-rate maximization via an iterative \textit{weighted minimum mean square error} (WMMSE) algorithm, while \cite{shen2018fractional} reformulates the problem using an equivalent fractional programming approach. However, these methods require `global' instantaneous \textit{channel state information} (CSI) and involve computationally intensive iterative updates.
Global CSI requires each cell to obtain the CSI of neighboring cells, which in turn necessitates inter-cell signaling and leads to additional overhead and synchronization challenges. 

Therefore,  alleviating the need for global CSI is critically important. To this end, a decentralized WMMSE was proposed in \cite{shi2011iteratively}, and a distributed coordinated beamforming method based on local CSI was developed in \cite{choi2012distributed}. However, the former needs inter-cell information exchange and  both methods still depend on iterative optimization procedures. {In \cite{bhagavatula2010adaptive}, effective sum-rate-maximizing cooperative beamforming is achieved using adaptive limited feedback; however, the approach requires coordination and CSI exchange among BSs.}
Furthermore, the aforementioned optimization methods assume the availability of perfect CSI at the BS \cite{shen2012distributed}. Obtaining perfect CSI is challenging for several reasons. For example, in \textit{time-division duplex}  systems, downlink CSI is commonly inferred from uplink pilots under the assumption of channel reciprocity. However, this assumption is often violated due to non-reciprocal radio-frequency chains in BS and user equipment (UE) \cite{raeesi2018estimation}. In \textit{frequency-division duplex}  systems, CSI estimation is based on downlink pilots and UE feedback, which introduces substantial signaling overhead.

Various techniques have been developed for CSI estimation \cite{park2015iterative,shen2020enhanced,lin2025channel,kocharlakota2021impact}, with pilot-aided methods such as \textit{least-squares} (LS) and \textit{minimum mean-squared-error} (MMSE) being the most common \cite{lin2025channel}. Orthogonal pilots across multi-cell yield accurate estimates but incur high overhead, limiting scalability. Pilot reuse reduces overhead, but causes pilot contamination, increasing estimation errors \cite{kocharlakota2021impact}. To address this, strategies such as coordinated pilot assignment \cite{shen2020enhanced}, regularized LS/MMSE \cite{park2015iterative}, and hybrid time-multiplexed/superimposed pilots \cite{lin2025channel} have been used. Nevertheless, estimating CSI in multi-cell networks remains challenging due to the tradeoff between accuracy, overhead, and pilot interference. {Beamforming optimization has also been studied for integrated sensing and communication \cite{xiu2026robust, ren2025drl}. }

Deep learning (DL)–based CSI estimation offers competitive performance with reduced overhead in multi-cell networks \cite{liao2019deep,bai2019deep,he2018deep}. However, existing approaches have practical limitations. For example, \cite{liao2019deep} improves estimation accuracy but assumes perfect CSI or known CSI distributions during training. The method in \cite{bai2019deep} requires large amounts of labeled CSI data, and \cite{he2018deep} estimates uplink CSI and relies on perfect channel reciprocity to infer downlink CSI. In practice, hardware imperfections often violate reciprocity, resulting in significant errors in time-varying channels.

Recently, multi-agent \textit{deep reinforcement learning} (DRL) has emerged as a powerful distributed framework for learning statistical information about unknown wireless channels through interaction with dynamic multi-cell environments. It eliminates the need for explicit channel statistical models, channel reciprocity, or large CSI training datasets. Moreover, DRL can effectively address uplink–downlink CSI mismatches caused by feedback delays or imperfect channel reciprocity, since downlink CSI can be directly estimated at BS. The effectiveness of DRL-based CSI estimation has been demonstrated in \cite{kim2022semi, chu2022deep, zhang2024often}. However, the performance of DRL critically depends on the design of the reward function. Most existing DRL approaches \cite{ge2023deep,liu2023double,dahal2023multi,madan2026independen,bi2025model,liu2025coordinated,dahal2025deep,vaezi2023deep} adopt the \textit{signal-to-interference-plus-noise ratio} (SINR) as the reward, which relies on global CSI, i.e., the CSI of the interfering cells should be known by the serving cell, which is very challenging in practice.


\begin{table*}[t]
\centering
\caption{{Comparison of existing multi-cell interference mitigation methods with the proposed framework.}}
\label{tab:comparison}
\footnotesize
\renewcommand{\arraystretch}{1.5}
\setlength{\tabcolsep}{5pt}
\begin{tabular}{|c|l|l|l|l|}
\hline 
& \textbf{Reference} & \textbf{Approach} & \textbf{Requirement} & \textbf{Main Limitation} \\
\hline \hline
\multirow[c]{3}{*}{\rotatebox{90}{{Centralized}}}
 & \cite{shi2011iteratively,shen2018fractional} & WMMSE; fractional programming & Global perfect CSI & Iterative; needs CSI exchange \\
\cline{2-5}
& \cite{bhagavatula2010adaptive} & Cooperative beamforming & Inter-BS CSI sharing & CSI/feedback overhead; requires BS coordination \\
\cline{2-5}
 & \cite{liu2025coordinated,dahal2025deep,vaezi2023deep} & DRL with SINR reward & Global CSI for reward & Reward needs interfering-cell CSI \\
\hline \hline
\multirow[c]{3}{*}{\rotatebox{90}{{Distributed}}}
 & \cite{choi2012distributed,shen2012distributed} & Distributed beamformer and power design & Local perfect CSI & Per-slot iterations; perfect CSI \\
\cline{2-5}
& \cite{ge2023deep,liu2023double,dahal2023multi,madan2026independen}
& DRL for beamforming and power control
& Limited information exchange & Still central dependence; poor scalability \\
\cline{2-5}
 & \textbf{This paper} & Joint CSI estimation and power allocation & Local uplink signals only &  Reduced surrogate accuracy at low SLNR. \\
\hline
\end{tabular}
\end{table*}

{In this paper, we tackle} the above challenges by developing a novel multi-agent DRL framework that optimizes beamforming using a \textit{signal-to-leakage-plus-noise ratio} (SLNR)–based reward.  The main advantage of SLNR is that it enables fully distributed implementation, as it relies only on locally available measurements at each BS, unlike SINR, which requires global CSI \cite{patcharamaneepakorn2012equivalence,shen2016transmitter}. In the proposed framework, each BS estimates downlink CSI in real time, constructs beamforming vectors, and uses SLNR as a learning reward, guiding the agent to enhance its desired signal while controlling interference leakage to neighboring cells.

Employing an SLNR-based reward, the proposed framework learns beamforming strategies through a distributed DRL architecture that jointly performs downlink CSI estimation and power allocation using uplink pilot observations. The framework comprises two neural networks: one infers downlink CSI from uplink pilots, while the other determines transmit power; their outputs are combined to construct the beamforming vector at each BS.

The reward function is based on local power measurements. Each BS computes the desired signal power and inter-cell interference leakage for all UEs within its coverage using its estimated CSI, transmit power, and previously used beamforming vectors. These measurements are averaged to generate a reward for each agent, reflecting interference mitigation and sum-rate performance. Our main contributions are summarized as follows:

\begin{itemize}
\item We develop a distributed multi-agent DRL framework in which each BS independently learns beamforming and power allocation strategies using only locally measured information. This enables inter-cell interference mitigation and sum-rate enhancement without requiring inter-cell signaling. To guide the DRL process, we introduce a novel SLNR-based reward function that jointly promotes desired signal enhancement and interference leakage suppression, thereby overcoming the limitations of SINR-based rewards that rely on global CSI.


\item We exploit the structure of beamforming to jointly perform downlink CSI estimation from uplink pilots and beamforming optimization, considering both orthogonal pilot transmission and pilot contamination scenarios. To this end, we design a neural network with two subnetworks: one for downlink CSI estimation and the other for transmit power allocation, whose outputs are combined to construct the downlink beamforming vector. Furthermore, to enable efficient training, we develop a low-complexity approach for beamforming and reward computation based on dimension reduction, avoiding large matrix inversions while maintaining near-optimal performance.



    \item We frame interference leakage evaluation as a hypothesis testing problem, where each BS assesses the effectiveness of leakage mitigation by comparing the current and previous expected inter-cell interference leakage power. The expected interference leakage power act as an indicator of the algorithm’s effectiveness to suppress interference.
\end{itemize}

We demonstrate the effectiveness of the proposed distributed DRL framework through extensive simulations and computational analysis. The results show that the algorithm is robust and consistently converges to stable interference leakage power under various settings, including the pilot contamination scenario, where the number of pilots is smaller than the number of UEs.

The remainder of this paper is organized as follows. Section~\ref{sec:model} introduces the system model. The {distributed
optimization} for DRL framework is discussed
in Section~\ref{sec:Distributed_framework}. The proposed DRL algorithm framework for
a downlink beamforming is proposed in Section~\ref{sec:Proposed_framework}. Simulation setup and performance measures are shown in Section~\ref{sec:Setup} Numerical results and conclusions are given in Section~\ref{sec:intro} and Section~\ref{sec:Conclusions},
respectively.


\section{System Model} \label{sec:model}
We consider a downlink multi-cell multi-user network with $L$ cells, where in each cell a centrally located BS simultaneously serves its associated single-antenna UEs.   Each BS is equipped with uniform linear array of $M$ antennas. Let $\mathcal{U}_\ell = \{1,2,\dots,U_\ell\}$ denote the set of UEs in the $\ell$th cell. Cell $\ell$ is assumed to serve up to $U_\ell$ UEs in the set $\mathcal{U}_\ell$, and all BSs operate over the same frequency band. We define the channel vector from the $j$th BS to $u$th UE in the $\ell$th cell as $\mathbf{h}_{\ell,j,u_\ell}   \sim \mathcal{N}_{\mathbb{C}}(\mathbf{0}, \mathbf{R}_{\ell,j,u_\ell})$. Here $\mathbf{R}_{\ell,j,u_\ell} \in \mathbb{C}^{M \times M}$ is the channel covariance matrix with $\mathbf{R}_{\ell,j,u_\ell} = \beta_{\ell,j,u_\ell}\mathbf{I}_M$, where $\beta_{\ell,j,u_\ell} = \left( 1 + \frac{d_{\ell,j,u_\ell}}{d_0} \right)^{-\beta}$ models the large-scale path loss.  
Here, $d_{\ell,j,u_\ell}$ is the distance between the $j$th BS and the $u_\ell$th UE in the $\ell$th cell, $d_0$ is the reference distance for the path loss, and $\beta$ is the path loss exponent.

In the downlink transmission, let $s_{u_\ell}$ represent the data symbol sent from the $\ell$th BS to the $u$th UE. The received signal at this UE can be expressed as
\begin{align}\label{eq:received_signal_updated}
        \begin{split}
        y_{\ell,u_\ell} = \mathbf{h}^H_{\ell,\ell,u_\ell}\mathbf{w}_{\ell,u_\ell} s_{u_\ell}
        + \sum_{k_\ell \in \mathcal{U}_\ell \setminus \{u_\ell\}} \mathbf{h}^H_{\ell,\ell,u_\ell}\mathbf{w}_{\ell,k_\ell} s_{k_\ell} 
         \\ + \sum_{j \neq \ell} \sum_{k_j \in \mathcal{U}_j} \mathbf{h}^H_{\ell,j,u_\ell} \mathbf{w}_{j,k_j} s_{k_j} 
        + n_{\ell,u_\ell},
        \end{split}
\end{align} 
where $\mathbf{w}_{j,u_\ell} \in \mathbb{C}^{M \times 1}$ is the beamforming vector for $u_\ell$th UE in the $\ell$th BS,  $n_{\ell,u_\ell} \in \mathcal{CN}(0,\,N_0)$ is the {complex Gaussian} noise at the $u_\ell$th UE with zero mean and variance $N_0$, and the signal transmitted from the $j$th BS  is $
     {\mathbf{x}_{j}} = \sum_{u_j=1}^{U_j}\mathbf{w}_{j,u_j}s_{u_j}
    $. In addition, $\mathbb{E}{[|\mathbf{x}_{j}|^2]} = P_{j}$ and $\mathbb{E}{[|{s}_{u_j}|^2]} = P_{j,u_j}$, where $P_{j}$ and $P_{j,u}$ represent the transmit power of $j$th BS and the power allotted by the $j$th BS to $u_j$th UE, respectively. Then, the SINR at the $u$th UE in the $\ell$th cell is given by 
\begin{align}
\label{eq:SINR} 
        \gamma_{\ell,u_\ell}^{\rm SINR}  = \dfrac{|\mathbf{h}_{\ell,\ell,u_\ell}^H\mathbf{w}_{\ell,u_\ell}|^2}{
        N_0
        + \hspace{-0.4cm} \sum\limits_{k_\ell \in \mathcal{U}_\ell \setminus \{u_\ell\}} \hspace{-0.5cm}
        |\mathbf{h}_{\ell,\ell,u_\ell }^H\mathbf{w}_{\ell,k_\ell}|^2
        + \sum\limits_{j \neq \ell} \sum\limits_{k_j \in \mathcal{U}_j} 
        |\mathbf{h}_{\ell,j,u_\ell}^H\mathbf{w}_{j,k_j}|^2 }. 
                 \end{align}


Based on \eqref{eq:SINR}, computing the SINR of the $u$th UE in the $\ell$th cell requires not only its own beamforming vector $\mathbf{w}_{\ell,u_\ell}$ and desired downlink CSI $\mathbf{h}_{\ell,\ell,u_\ell}$, but also information from all interfering cells $j \neq \ell$. Specifically, this includes the cross-channel CSIs $\mathbf{h}_{\ell,j,u_\ell}$ from interfering BSs and the corresponding beamforming vectors $\mathbf{w}_{j,u_j}$ for $u_j = 1, \ldots, U_j$. Therefore,  optimizing the SINR per-cell inherently couples the beamforming solution of that cell with the beamforming solutions of other cells. Traditional methods, such as coordinated transmission, treat the entire multi-cell network as a single large cell and employ zero-forcing beamforming to cancel the interference term. However, such methods require extensive cooperation between cells, including the exchange of CSI and the centralized optimization of beamforming vectors which leads to significant signaling overhead~\cite{bjornson2013optimal} and limits their practical deployment. In the following, we propose a practical distributed optimization framework.

\section{Distributed Optimization for DRL Framework}
\label{sec:Distributed_framework}
In this section, we formulate the per-cell SLNR optimization problem in a distributed setting and cast it as an MDP for DRL-based optimization.

\subsection{Per-Cell SLNR Optimization}
To decouple inter-cell optimization, we adopt SLNR instead of SINR as the performance metric. This enables independent optimization at each BS. The SLNR \cite{boukhedimi2017coordinated}  of the $u$th UE in the $\ell$th cell is \begin{align} \label{eq:SLNR} 
\gamma_{\ell,u_\ell}^{\rm SLNR} 
        = \dfrac{|\mathbf{h}_{\ell,\ell,u_\ell}^H\mathbf{w}_{\ell,u_\ell}|^2}{
        N_0 + \hspace{-0.4cm}
        \sum\limits_{k_\ell \in \mathcal{U}_\ell \setminus \{u_\ell\}} \hspace{-0.5cm}
        |\mathbf{h}_{\ell,\ell,{k_\ell} }^H\mathbf{w}_{\ell,{u_\ell}}|^2
        + \sum\limits_{j \neq \ell} \sum\limits_{k_j \in \mathcal{U}_j} 
        |\mathbf{h}_{j,\ell,{k_j}}^H\mathbf{w}_{\ell,{u_\ell}}|^2 }. 
        \end{align}

{In this expression,
$
S_{\ell,u_\ell}
\triangleq
|
\mathbf{h}_{\ell,\ell,u_\ell}^{\mathrm{H}}
\mathbf{w}_{\ell,u_\ell}
|^2
$
denotes the desired signal power, while
$
I_{\ell,u_\ell}^{\rm Total}
=
I_{\ell,u_\ell}^{\rm Intra}
+
I_{\ell,u_\ell}^{\rm Inter}
$
represents the total leakage power, comprising the
intra-cell and inter-cell leakage components, respectively, defined as
\begin{align*} 
I_{\ell,u_\ell}^{\rm Intra}
\triangleq \hspace{-.6cm}
\sum_{k_\ell \in \mathcal{U}_\ell \setminus \{u_\ell\}} \hspace{-.5cm}
|
\mathbf{h}_{\ell,\ell,k_\ell}^{\mathrm{H}}
\mathbf{w}_{\ell,u_\ell}
|^2, \;\; 
I_{\ell,u_\ell}^{\rm Inter}
\triangleq
\sum_{j \neq \ell}
\sum_{k_j \in \mathcal{U}_j}
|
\mathbf{h}_{j,\ell,k_j}^{\mathrm{H}}
\mathbf{w}_{\ell,u_\ell}
|^2.
\end{align*}
}


The key difference between the SLNR in~\eqref{eq:SLNR} and the SINR in~\eqref{eq:SINR} lies in the interference term in the denominator. { In cell $\ell$, the SLNR accounts for the interference leakage caused by the beamforming vector $\mathbf{w}_{\ell,u_\ell}$ through the channels $\mathbf{h}_{\ell,j,k_j}$ to other UEs $k_j\in\mathcal{U}_j$, both within the same cell and in neighboring cells. In contrast, the SINR is determined by the interference received from transmissions in other cells through the channels $\mathbf{h}_{j,\ell,k_j}$, $k_j\in\mathcal{U}_j$. Since these interference terms are measured at BS $j$, they must be conveyed to BS $\ell$ through backhaul signaling in order to compute the SINR.

SLNR is monotonically aligned
with SINR  since the total leakage generated by all BSs coincides with the total
interference received by all UEs, i.e., reducing leakage at every BS reduces the received 
interference from the network \cite{boukhedimi2017coordinated}. However,  the leakage term depends only on the local beamformer and the CSI estimated at BS $\ell$ from uplink pilot signals. Hence, each agent optimizes (reduces) the interference it generates rather than optimizing (minimizing) the interference it receives. As a result, the reward can be computed using only locally available information, eliminating the need for backhaul CSI exchange and enabling fully distributed policy updates. Mathematically, the achievable rate of the $u$th UE in the $\ell$th cell is
\begin{equation}\label{eq:rate_SINR}
R_{\ell,u_\ell}=\log_2\!\left(1+\gamma_{\ell,u_\ell}^{\rm SINR}\right),
\end{equation}
which depends on the SINR and therefore cannot be computed using only local information available at the BS. To circumvent this limitation, we define SLNR-based \textit{surrogate} objective as
\begin{align}\label{eq:surrogate_SLNR}
\tilde{R}_{\ell,u_\ell}
=\log_2\!\left(1+\gamma_{\ell,u_\ell}^{\rm SLNR}\right)
\approx
\log_2\!\left(\gamma_{\ell,u_\ell}^{\rm SLNR}\right).
\end{align}

It is important to note that \eqref{eq:surrogate_SLNR} is used 
solely as a surrogate objective for computing rewards during 
training. {All reported achievable rates are computed using 
the original SINR-based expression in \eqref{eq:rate_SINR}.}
Furthermore, the approximation in \eqref{eq:surrogate_SLNR} 
follows from the high-SLNR assumption adopted throughout this work.
We adopt this approximation to simplify beamforming design and 
improve the tractability of the proposed algorithm, consistent 
with previous work \cite[eq. (6)]{bhagavatula2010adaptive}.
{Thus, the proposed surrogate reward is primarily 
suited to moderate-to-high SLNR operating regimes.}

{
\begin{rem}
        The SLNR can serve as an effective proxy for the SINR in
statistically symmetric networks with rich scattering, balanced
transmit powers and cell loads, and  large antenna
dimensions, where received interference and generated leakage
tend to concentrate around similar values.
\end{rem}}

{The asymptotic analysis in~\cite[Theorem 3]
{boukhedimi2017coordinated} establishes that, under equal
power allocation among users within each cell and unit-norm
precoding, the leakage generated by individual beams within
each cell becomes asymptotically uniform as the antenna and
user dimensions grow proportionally. If leakage is uniform
across all beams in the network, the proposed logarithmic
SLNR surrogate constitutes a lower bound on the SINR-based
sum rate by Jensen's inequality (see Appendix~A). The two objectives
approximately coincide when the received interference is
also nearly uniform and the SINRs are sufficiently high.}

Under the SLNR given in~\eqref{eq:SLNR}, optimizing $\mathbf{w}_{\ell,u_\ell}$ requires only local downlink CSI between the serving BS and the UEs in its own and neighboring cells, which can be obtained via uplink pilot estimation. More importantly, since the required CSI information can be measured locally in the $\ell$th BS, that is, $\mathbf{h}_{\ell,\ell,{u_\ell}}$, $\mathbf{h}_{\ell,\ell,{k_\ell}}$, and $\mathbf{h}_{j,\ell,{k_\ell}}$ for UEs in the $\ell$th cell and adjacent cells with $j \neq \ell$, the use of SLNR, unlike that of SINR, effectively decouples the beamforming design across cells. Consequently, multi-cell sum-rate maximization problem can be formulated as a set of independent per-cell optimization problems, enabling fully distributed beamforming design.

    
\begin{figure}[t]
		\centering
		\includegraphics[width=8.8cm]{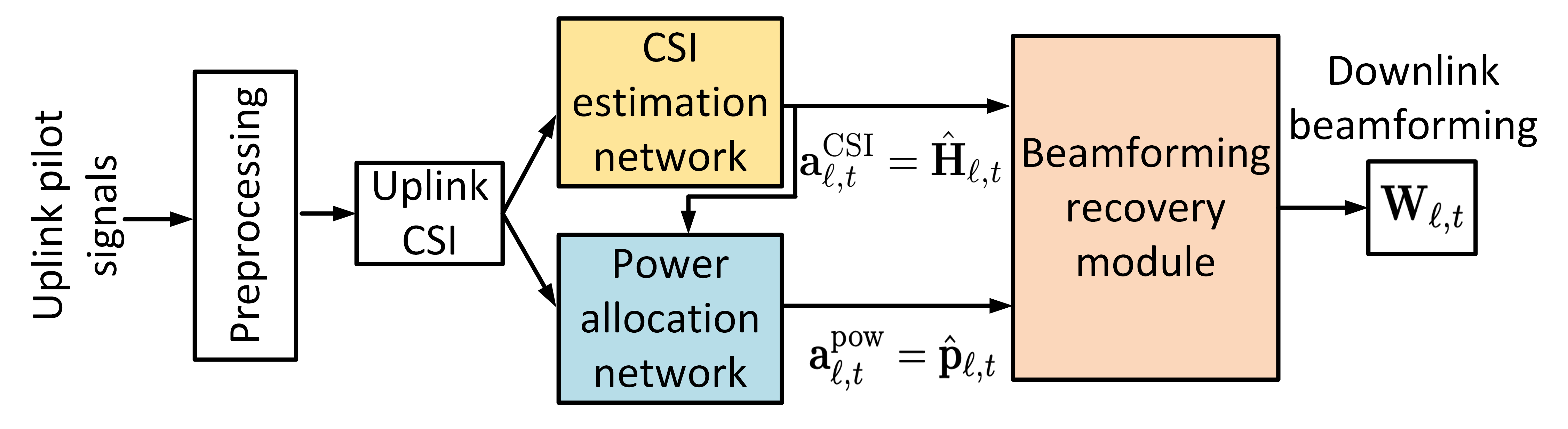}
		\caption{{Proposed framework for estimating the downlink beamformer and its transmit power from uplink pilot signals.}}
		\label{fig:converge}
	\end{figure}
    
\subsection{Distributed Optimization Formulation}
For the $\ell$th cell, the beamforming design seeks to maximize the aggregate SLNR-based sum-rate of its associated UEs. The corresponding per-cell optimization problem is formulated as
    \begin{align}
        \max_{\mathbf{w}_{\ell,{u_\ell}}} \; & \sum_{{u_\ell}=1}^{U_\ell}{\tilde{R}_{\ell,{u_\ell}}} \quad
        \text{s.t. } \;  \sum_{{u_\ell}=1}^{U_\ell} \|{\mathbf{w}_{\ell,{u_\ell}}}\|^2 \le P_\ell.
        \label{eq:percell_max}
    \end{align}
    
To solve \eqref{eq:percell_max}, we decompose the beamforming vector as $\mathbf{w}_{\ell,u_\ell} = \sqrt{p_{\ell,u_\ell}} \mathbf{f}_{\ell,u_\ell}$, where $|\mathbf{f}_{\ell,u_\ell}| = 1$ for $u_\ell = 1,\dots,U_\ell$ denotes the beamforming direction, and $p_{\ell,u_\ell}$ represents the transmit power allocated to the $u_\ell$th UE in the $\ell$th cell.
\begin{figure*}[!t]
\centering
    \begin{equation}
\begin{aligned}\label{eq:slr_objective} 
        \sum_{{u_\ell}=1}^{U_\ell}{\tilde{R}_{\ell,{u_\ell}}} 
        &\approx \sum_{u_\ell=1}^{U_\ell}\log_2\big(\gamma_{\ell,u_\ell}^{\rm SLNR}\big)
        &= \log_2 \Bigg( \prod_{{u_\ell}=1}^{U_\ell}\frac{
        p_{\ell,{u_\ell}} \, |\mathbf{h}_{\ell,\ell,{u_\ell}}^H\mathbf{f}_{\ell,{u_\ell}}|^2
        }{N_0+\hspace{-0.3cm}\sum\limits_{k_\ell \in \mathcal{U}_\ell \setminus \{{u_\ell}\}} 
            \hspace{-0.3cm}p_{\ell,{u_\ell}}|\mathbf{h}_{\ell,\ell,{u_\ell}}^H\mathbf{f}_{\ell,{u_\ell}}|^2+ \sum\limits_{j \neq \ell} \sum\limits_{k_j \in \mathcal{U}_j}  p_{\ell,{u_\ell}}|\mathbf{h}_{j,\ell,{k_j}}^H\mathbf{f}_{\ell,{u_\ell}}|^2} 
        \Bigg).
        \end{aligned}	
    \end{equation}
    \end{figure*}
Then, using \eqref{eq:surrogate_SLNR}, the objective function in \eqref{eq:percell_max} can be approximated as \eqref{eq:slr_objective}, shown on top of the next page.
The per-cell sum-rate optimization maximization problem in \eqref{eq:percell_max}, which is distributed, can be formulated as follows
    \begin{equation}
        \begin{aligned}
            \min_{\{p_{\ell,{u_\ell}}, \mathbf{f}_{\ell,{u_\ell}}\}} \quad & 
            \prod_{{u_\ell}=1}^{U_\ell} \Big[ 
            \frac{N_0}{|\mathbf{h}_{\ell,\ell,{u_\ell}}^H\mathbf{f}_{\ell,{u_\ell}}|^2} p_{\ell,{u_\ell}}^{-1} 
            + {} \\[4pt]
            & 
            \frac{\displaystyle {\hspace{-0.3cm}\sum\limits_{k_\ell \in \mathcal{U}_\ell \setminus \{{u_\ell}\}} 
    \hspace{-0.3cm}|\mathbf{h}_{\ell,\ell,k_\ell }^H\mathbf{f}_{\ell,{u_\ell}}|^2+ \sum\limits_{j \neq \ell} \sum\limits_{k_j \in \mathcal{U}_j}  |\mathbf{h}_{j,\ell,k_j}^H\mathbf{f}_{\ell,{u_\ell}}|^2} }
            {|\mathbf{h}_{\ell,\ell,{u_\ell}}^H\mathbf{f}_{\ell,{u_\ell}}|^2} 
            \Big] \\
            \text{s.t.} \quad &         \sum_{{u_\ell}=1}^{U_\ell} p_{\ell,{u_\ell}} \le P_\ell.  \label{eq:alt_opt1}
        \end{aligned}
    \end{equation}
    We solve the above in two steps, as described below. 
\begin{lem}\label{lem1}
    For a given power allocation $p_{\ell,{u_\ell}}$, the optimal beamforming direction $\mathbf{f}^*_{\ell,{u_\ell}}$   in  \eqref{eq:alt_opt1} is given by \eqref{eq:optimal_beam}.
\end{lem}
\begin{proof}
See Appendix~B.
\end{proof}

The optimal direction in \eqref{eq:optimal_beam} relies on downlink CSI, which is imperfect in practice due to estimation errors and feedback delays.
 Next, when the beamforming direction is fixed, the power allocation $p_{\ell,{u_\ell}}$ can be computed. Since the beamforming vector is given by $\mathbf{w}_{\ell,u_\ell} = \sqrt{p_{\ell,u_\ell}} \mathbf{f}_{\ell,u_\ell}$, we must jointly optimize the directions and power allocations. This joint optimization is challenging due to imperfect CSI and exponential growth of the solution space with the number of UEs and cells.  As shown in Fig.~\ref{fig:converge}, downlink beamforming is performed using uplink pilot signals. After preprocessing, the uplink CSI is fed into two networks for CSI estimation ($\mathbf{a}_{\ell,t}^{\rm CSI} = \hat{\mathbf{H}}_{\ell,t}$) and power allocation (${\mathbf a_{\ell,t}^{\rm pow}} =\hat{\mathbf{p}}_{\ell,t}$). These outputs are then used by a beamforming recovery module to compute the downlink beamforming weights matrix $\mathbf{W}_{\ell,t}$.


\begin{figure*}[!t]
\vspace{-.8cm}
    \centering
        \begin{equation}
            \begin{aligned}
                \mathbf{f}^*_{\ell,u_\ell} = \frac{\Big(\mathbf{I}_{M} + \frac{p_{\ell,u_\ell}}{N_0} \sum\limits_{k_\ell \in \mathcal{U}_\ell \setminus \{u_\ell\}} 
                \hspace{-0.3cm}\mathbf{h}_{\ell,\ell,k_\ell }\mathbf{h}_{\ell,\ell,k_\ell }^H + \frac{p_{\ell,u_\ell}}{N_0}\sum\limits_{j \neq \ell} \sum\limits_{k_j \in \mathcal{U}_j}  \mathbf{h}_{j,\ell,k_j}\mathbf{h}_{j,\ell,k_j}^H\Big)^{-1} \mathbf{h}_{\ell,\ell,u_\ell}}{\Big\|\Big(\mathbf{I}_{M} + \frac{p_{\ell,u_\ell}}{N_0} \sum\limits_{k_\ell \in \mathcal{U}_\ell \setminus \{u_\ell\}} 
                \hspace{-0.3cm}\mathbf{h}_{\ell,\ell,k_\ell }\mathbf{h}_{\ell,\ell,k_\ell }^H +\frac{p_{\ell,u_\ell}}{N_0} \sum\limits_{j \neq \ell} \sum\limits_{k_j \in \mathcal{U}_j}  \mathbf{h}_{j,\ell,k_j}\mathbf{h}_{j,\ell,k_j}^H\Big)^{-1} \mathbf{h}_{\ell,\ell,u_\ell}\Big\|}, \quad {u_\ell \in \mathcal{U}_\ell}.
            \end{aligned} \label{eq:optimal_beam}
        \end{equation}
        \rule{\textwidth}{0.4pt}
    \end{figure*}

\subsection{MDP Formulation for the DRL Algorithm}\label{sec:MDP}

To jointly optimize {beamforming} direction and power allocation, we reformulate the optimization problem in \eqref{eq:alt_opt1} as an MDP  with the ultimate goal of maximizing the per-cell sum-rate. In Section~\ref{sec:Proposed_framework}, we demonstrate how this MDP allows each BS to approximately but efficiently solve the optimization problem in \eqref{eq:alt_opt1} using a DRL algorithm. In the following, we detail our MDP formulation.

\begin{itemize}
\item {\textit{State}:} The state of the MDP at $t$th time step is given as 
    \begin{equation}
    {\mathbf{s}}_{\ell,t} = \rm vec(\tilde{\mathbf{Y}}_{\ell}), 
    \label{eq:state}
    \end{equation}
where $\tilde{\mathbf{Y}}_\ell \in \mathbb{C}^{M \times \tau_p}$ is uplink CSI  and $\tau_p$ is the length of the pilot sequence. The preprocessing required to obtain the uplink CSI from the received pilot signals is explained in detail in Section~\ref{sec:preprocessing}. We include the uplink CSI estimate at the $\ell$th BS for both orthogonal pilot and pilot contaminated regimes. When $\tau_p \ge \sum_{j=1}^{L} U_j$, the estimate is noise limited, whereas for $\tau_p < \sum_{j=1}^{L} U_j$, pilot reuse introduces contamination. Both cases are analyzed. {The next state is the uplink CSI estimated at that time step and is therefore independent of the action taken at $t$}
    
\item {\textit{Action}:} The action set of the MDP at the $\ell$th BS during the $t$th time slot consists of the estimated downlink CSIs for the UEs served by $\ell$th BS and for the UEs in neighboring cells, together with the transmit power allocation vectors for the UEs in $\ell$th cell. The estimated downlink CSI as an action is given by
    \begin{align}\label{action}
        \mathbf{a}_{\ell,t}^{\rm CSI} = \hat{\mathbf{H}}_{\ell,t} = [ \operatorname{Re}\{\hat{\mathbf{H}}_{\ell,t}\}, \operatorname{Im}\{\hat{\mathbf{H}}_{\ell,t}\} ],
    \end{align}
where $\hat{\mathbf{H}}_{\ell,t} = \{\hat{\mathbf{h}}_{j,\ell,1} \ldots \hat{\mathbf{h}}_{j,\ell,U_j}\}_{j=1}^L \in \mathbb{C}^{M \times \sum_{j=1}^L U_j}$, and $\operatorname{Re}\{\hat{\mathbf{H}}_{\ell,t}\}$ and $\operatorname{Im}\{\hat{\mathbf{H}}_{\ell,t}\}$ denote the real and imaginary parts of the estimated downlink CSI $\hat{\mathbf{H}}_{\ell,t}$, respectively. The power control for the $u_\ell$th UE served by the $\ell$th BS at $t$th learning time step is given by
    \begin{equation}
    \begin{aligned} \label{eq:power command}
      P_{\ell,u_\ell,t} := 
          {{   {P_{\ell,u_\ell,t-1}+PC_{\ell,u_\ell,t}} }}, 
    \end{aligned}
    \end{equation}
in which $PC_{\ell,u_\ell,t}$ is power control command for $u$th UE at  $\ell$th BS which is $+ 1$dB or $-1$dB depending on  the action. {If $\sum_{u_\ell=1}^{U_\ell} P_{\ell,u_\ell,t} > P_\ell$, then $PC_{\ell,u_\ell,t}$ will be pushed to $-1$dB to obey total power limit.} The power vector for the UEs served by $\ell$th BS is given as
    \begin{align}\label{eq:Actions}
        {\mathbf a_{\ell,t}^{\rm pow}} =\hat{\mathbf{p}}_{\ell,t}  = { \{\underbrace{a_{\ell,u_\ell,t}^1}_\text{power control}\}_{u_\ell=1}^{U_\ell}},
    \end{align}
Each element of the action set takes a value of either 0 or 1. Specifically, for $u_\ell$th UE at $\ell$th BS, $a_{\ell,u_\ell,t}^1 = 0$ corresponds to decreasing the power by 1 dB, while $a_{\ell,u_\ell,t}^1 = 1$ corresponds to increasing the power by 1 dB.

\item {\textit{Reward}:} The reward function $r_{\ell,t}$ of the MDP is designed based on the objective of the optimization problem in \eqref{eq:percell_max}. Designing an effective reward function is crucial for evaluating performance. The novel reward function is defined in Section~\ref{sec:DNRF}.  

\end{itemize}

{The action space comprises two outputs of the DRL agent: the estimated downlink CSI and the transmit power. The estimated CSI, together with the transmit power, is used to construct the beamforming vector, which affects the interference and, consequently, the environment.} Next, we present a computationally efficient algorithm for solving the proposed MDP formulation.

\section{The Proposed Algorithm Framework} \label{sec:Proposed_framework}
Unlike the {policy gradient} algorithm \cite{lillicrap2015continuous}, which assumes fully continuous action spaces, the proposed algorithm is designed for hybrid action spaces that involve both continuous and discrete action spaces. In the proposed framework, the actor network is the CSI estimation network performing continuous CSI estimation, while the critic network is the power allocation network that selects discrete power allocation actions. By explicitly modeling the hybrid action and tailoring the network architectures to the physical layer characteristics of wireless systems, the proposed algorithm enables stable, efficient learning and enhances system performance. Further details are provided in the following sections.


\subsection{Structure of Beamforming}
The optimal beamforming vectors for $u_\ell$th UE in $\ell$th BS can be constructed using the optimal beamforming direction given in \eqref{eq:optimal_beam} together with power allocation,  expressed as
\begin{equation}
    \mathbf{w}_{\ell,u_\ell}  = \sqrt{p_{\ell,u_\ell}}\mathbf{f}_{\ell,u_\ell}. 
    \label{eq:slrn_beamforming}
    \end{equation}
As seen, constructing the optimal beamforming vector for the $u_\ell$th UE served by the $\ell$th BS requires locally measured downlink CSI at the $\ell$th BS, namely $\mathbf{h}_{\ell,\ell,u_\ell}$, $\mathbf{h}_{\ell,\ell,k_\ell}$, and $\mathbf{h}_{j,\ell,k_\ell}$ corresponding to UEs in the serving and adjacent cells, together with the power allocated by the $\ell$th BS to the $u_\ell$th UE. The following subsection explains how the proposed framework estimates CSI and predicts power allocation.




\subsection{Key Modules of the Proposed Algorithm}

Based on the expression in (7), we propose a DRL-based approach to jointly learn the downlink CSIs and the power allocation vector with the goal of maximizing the sum-rate. The DRL framework consists of the following three modules.

\subsubsection{CSI estimation network} The input to the CSI estimation network is shown in Fig.~\ref{fig:Pstructure}, is ${\mathbf{s}}_{\ell,t}$. This network is represented as 
$\mu_\ell(\cdot | \boldsymbol{\theta}^{\mu_\ell}_{\ell,t})$, with output 
$\bar{\mathbf{H}}_{\ell,t} \in \mathbb{C}^{M \times \sum_{j=1}^L U_j}$. Here, 
{$\boldsymbol{\theta}^{\mu_\ell}_{\ell,t} = \{\bm{\theta}^a_1, \bm{\theta}^a_{h1}, \bm{\theta}^a_{h2}, \bm{\theta}^a_2\}$ is the set of network weights,} including input layer parameters $\bm{\theta}^a_1$, two hidden-layer parameters $\{\bm{\theta}^a_{h1}, \bm{\theta}^a_{h2}\}$, and output layer parameters $\bm{\theta}^a_2$. We represent the estimated downlink CSIs for all UEs in the network at $t$th time slot as $\bar{\mathbf{H}}_{\ell,t} = [\text{Re}(\bar{\mathbf{H}}_{\ell,t}), \text{Im}(\bar{\mathbf{H}}_{\ell,t})]$. For exploration, we add noise $\bm N_t$ as in \cite{lillicrap2015continuous} to the  output of the network. In this paper, we assume no prior knowledge of perfect CSI or channel statistics. Therefore, noise is used to mimic the effects of random processes that occur during data transmission.
\begin{equation}\label{add_noise1}
    \hat{\mathbf{H}}_{\ell,t} = \bar{\mathbf{H}}_{\ell,t} + \bm N_{t}.
\end{equation}
{The noise is modeled as $\bm{N}_t \sim \mathcal{N}_{\mathbb{C}}(\mathbf{0}, \sigma^2_n \mathbf{I})$, i.e., additive white Gaussian noise with variance $\sigma^2_n$, which is adopted for its generality, thereby broadening the applicability of the proposed method.} To validate the performance of CSI estimation network, we assume that each UE feedback its locally estimated CSI to the serving BS continuously for
$\Delta t$ time slots. Training is performed over $t=1, \dots,T$, {where $T$ denotes the total training time.} Each UE starts its feedback at $t_0$th time slot, where $1 \leq t_0 \leq T-\Delta t$. Once initiated, the UE continuously feedback its CSI $\Delta t$ consecutive time slots, i.e., over $t_0 \leq t \leq t_0 + \Delta t$. Numerous existing studies and patents have already proposed efficient methods for CSI feedback \cite{hu2023learnable,shehzad2024massive}. The estimated CSI $\hat{\mathbf{H}}_{\ell,t}$, can be decomposed as $\hat{\mathbf{H}}_{\ell,t} = \big[ \hat{\mathbf{H}}_{\ell,t}^{\rm loc} , \;\hat{\mathbf{H}}_{\ell,t}^{\rm inter} \big]$, where $\hat{\mathbf{H}}_{\ell,t}^{\rm loc} \in \mathbb{C}^{M \times U_\ell}$ and 
$\hat{\mathbf{H}}_{\ell,t}^{\rm inter} \in \mathbb{C}^{M \times \sum_{j \neq \ell} U_j}$ denote the estimated CSI of UEs served by $\ell$th BS and of UEs in other cells, respectively. Let $\mathbf{H}_{\ell,t}^{\rm loc}$ denote the true CSI at the $\ell$th BS for the $t$th time slot within the feedback interval. The mean-squared-error (MSE)-based loss at $\ell$th BS, computed at $t$th time step within feedback interval and normalized over $M$  and $U_\ell$, is defined as
\begin{equation}
L_{\ell,t}^{\rm CSI} = \frac{1}{M  U_\ell} 
\left\| \mathbf{H}_{\ell,t}^{\rm loc} - \hat{\mathbf{H}}_{\ell,t}^{\rm loc} \right\|^2_F, \quad 
t_0 \leq t \leq t_0+\Delta t. 
\end{equation}

\begin{figure}[t]
		\centering
		\includegraphics[width=7.9cm]{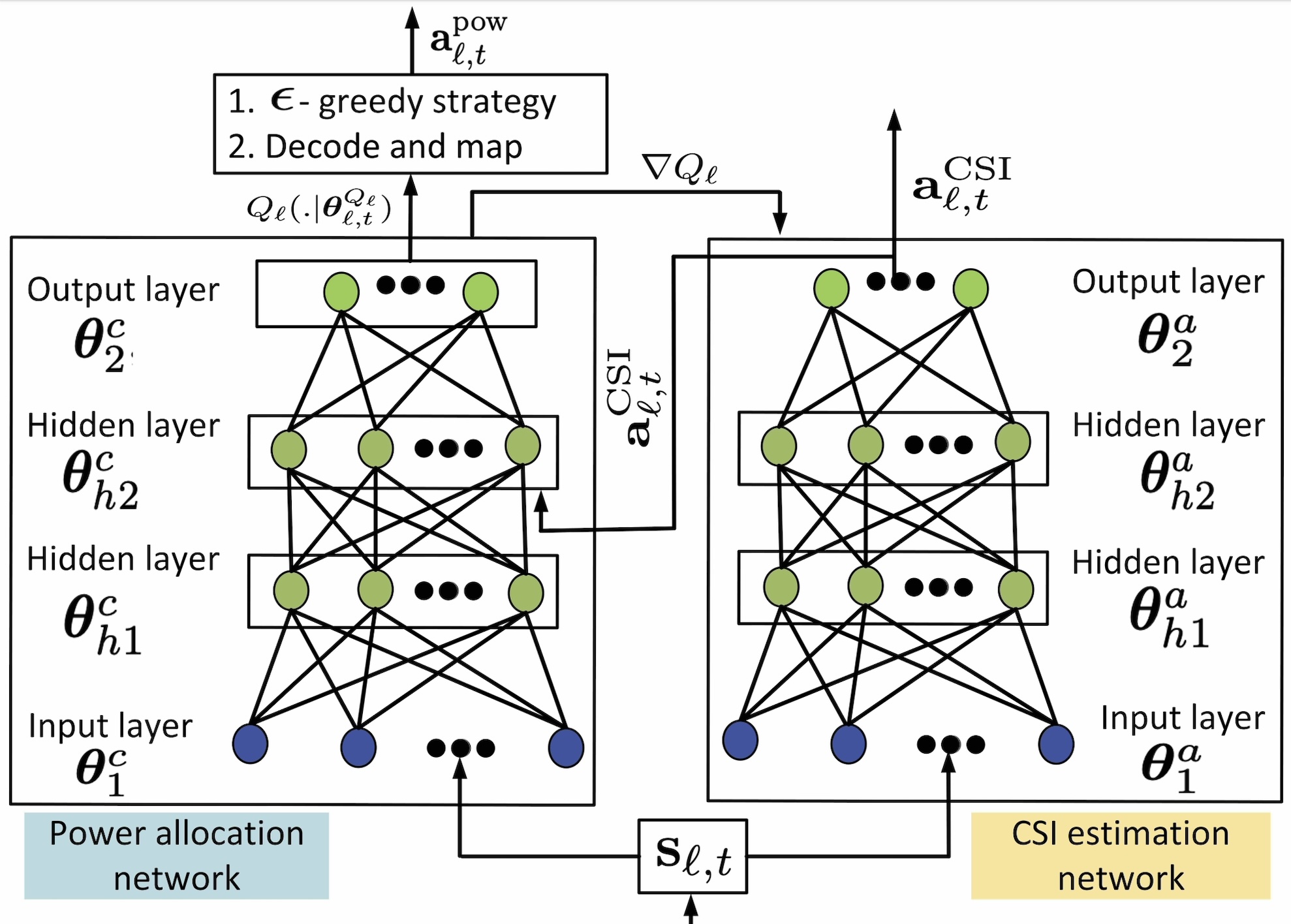}
		\caption{CSI estimation and power allocation network.} 
		\label{fig:Pstructure}
	\end{figure}
    
\begin{figure}[t]
		\centering
		\includegraphics[width=8.5cm]{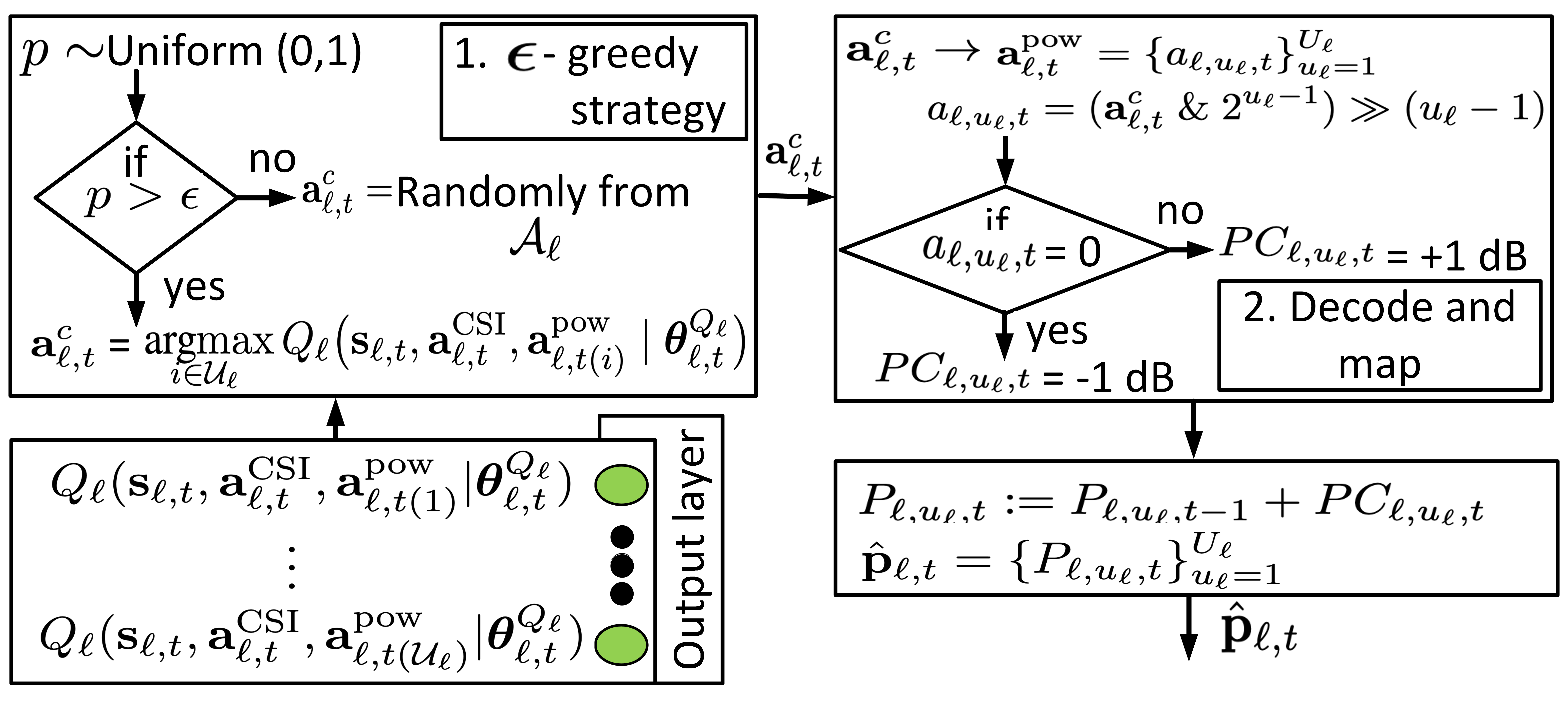}
		\caption{The power allocation network flow.} 
		\label{fig:PANF}
	\end{figure}
{The proposed framework operates without CSI feedback 
as long as the propagation environment remains statistically 
similar. When the environment changes significantly, the 
existing networks can be fine-tuned rather than retrained 
from scratch.}   
\subsubsection{Power allocation network} After obtaining the action via $\mu_\ell(\cdot |\boldsymbol{\theta}^{\mu_\ell}_{\ell,t})$, the power allocation network input includes the state ${\mathbf{s}}_{\ell,t}$ and the output $\mathbf{a}_{\ell,t}^{\rm CSI}$, which is fed into the power allocation network in the second hidden layer~\cite{lillicrap2015continuous}. Feeding actions into the hidden layer instead of the input layer is beneficial because it avoids increasing network parameters and reduces shortcut learning in DRL, while preserving the integrity of action representations~\cite{xu2019load}. The critic network is represented as $Q_\ell(\cdot | \bm\theta^{Q_\ell}_{\ell,t})$, where $\bm\theta^{Q_\ell}_{\ell,t} = \{\bm{\theta}^c_1, \bm{\theta}^c_{h1}, \bm{\theta}^c_{h2}, \bm{\theta}^c_2\}$ includes the input layer parameters $\bm{\theta}^c_1$, two hidden layer parameters $\{\bm{\theta}^c_{h1}, \bm{\theta}^c_{h2}\}$, and output layer parameters $\bm{\theta}^c_2$, as shown in Fig.~\ref{fig:Pstructure}. {Here, $\nabla Q_\ell$ denotes the gradient of $Q_\ell$ backpropagated to the CSI estimation network, enabling end-to-end training.} As shown in Fig.~\ref{fig:Pstructure} and explained in Fig.~\ref{fig:PANF}, the power vector is obtained in two steps. First, an $\epsilon$-greedy strategy selects the action: if a random number $p \sim \textit{Unif}(0,1) > \epsilon$, the action maximizing the $Q$-value is chosen as $\mathbf{a}_{\ell,t}^c = \arg\max_{i \in \mathcal{U}_\ell} Q_\ell\big(\mathbf{s}_{\ell,t}, \mathbf{a}_{\ell,t}^{\rm CSI}, \mathbf{a}_{\ell,t(i)}^{\rm pow} \mid \bm\theta^{Q_\ell}_{\ell,t}\big)$, {otherwise the action is selected randomly from $\mathcal{A}_\ell$, which is the action space for power allocation.} Second, the decode and map converts the power action $\mathbf{a}_{\ell,t}^{\rm pow}$ into transmit power updates. Specifically, the action 
$\mathbf{a}_{\ell,t}^{\rm pow}$ for each UE $u_\ell \in U_\ell$ is decoded using bitwise AND and shift operations to determine the adjustment direction. This update is applied to the previous power $P_{\ell,u_\ell,t-1}$ to form the new transmit power $P_{\ell,u_\ell,t}$, forming the power vector
\begin{equation}
\hat{\mathbf{p}}_{\ell,t} = \{ P_{\ell,u_\ell,t} \}_{u_\ell \in U_\ell}.
\end{equation}

To our knowledge, there is no method in the literature that can analytically find the optimal $p_{\ell,u_\ell}$ in \eqref{eq:slrn_beamforming} to maximize the sum-rate with lower complexity. We construct the beamforming vector using the CSI feedback collected over the interval $t_0 \leq t \leq t_0 + \Delta t$. With beamforming vector, the optimal power allocation is determined using a algorithm provided in Appendix C. {This power allocation approach is obtained via exhaustive search and is therefore the true optimal reference for validation.} The MSE loss at $\ell$th BS  is defined as
\begin{equation}
L_{\ell,t}^{\rm Pow} = \frac{1}{U_\ell} 
\|\mathbf{p}_{\ell,t}^{\star} - \hat{\mathbf{p}}_{\ell,t}\|^2_F, 
\quad t_0 \leq t \leq t_0 + \Delta t,
\end{equation}
where $\mathbf{p}_{\ell,t}^{\star}$ denote the optimal power vector for the UEs served by the $\ell$th BS for the $t$th time slot. 

\subsubsection{Beamforming recovery module} This module performs two key functions. First, it computes the downlink beamforming matrix using the downlink CSIs and power outputs. Second, it calculates the sum-rate in~\eqref{eq:slr_objective}, which serves as the reward for training. From the structure of the beamformer in~\eqref{eq:slrn_beamforming}, we observe that its calculation requires inverting a $M \times M$ matrix. Since direct matrix inversion has a computational complexity on the order of $\mathcal{O}(M^3)$, this operation becomes expensive as $M$ increases, e.g., when $M = 256$, 
this becomes impractical. To address this, we introduce a dimension reduction method,  and detailed in Section~\ref{sec:DRT}.

\subsection{Hybrid Training}
In the proposed DRL framework, the policy $\pi$ is defined as a joint mapping from the observation $\mathbf{s}_{\ell,t}$ to the CSI estimation and power allocation actions, i.e., $\pi(\mathbf{s}_{\ell,t}) = \big(\mathbf{a}_{\ell,t}^{\rm CSI}, \mathbf{a}_{\ell,t}^{\rm pow}\big)$. The policy aims to maximize the long-term system performance by jointly optimizing both decisions, and its objective is {the expected discounted cumulative return}. Thus, joint optimization problem for hybrid decisions can be expressed as
\begin{equation}
    \max_{\pi,\, \hat{\mathbf{H}}_{\ell,t}, \,\hat{\mathbf{p}}_{\ell,t}} 
    J(\pi) = {\mathbb{E}\Big[\sum_{k=0}^{\infty}\alpha^{k}\, r_{\ell,t+k}\;\Big|\;\pi\Big],}
\end{equation}
{where $\alpha\in[0,1)$ is the discount factor.} We maintain a replay memory dataset $\mathcal{D}= \{\mathbf{e}_{\ell,1}, \dots, \mathbf{e}_{\ell,t}\}$, where $\mathbf{e}_{\ell,t} = (\mathbf{s}_{\ell,t}, \mathbf{a}_{\ell,t}^{\rm CSI},\mathbf{a}_{\ell,t}^{\rm pow}, {r_{\ell,t}}, \mathbf{s}_{\ell,t+1})$.  During training, the proposed algorithm randomly samples a tuple from transitions in $\mathcal{D}$. Let $\mathbf{e}_{\ell,t}^b = \langle \mathbf{o}_b, \mathbf{a}_{\ell,b}^{\rm CSI},\mathbf{a}_{\ell,b}^{\rm pow}, {r}_b, \mathbf{o}^\prime_b \rangle$ denote the tuple. To enhance training stability, each network pair employs corresponding target networks whose parameters are periodically updated to track those of the CSI estimation and power allocation network, rather than being trained directly [32]. The target CSI estimation network and power allocation network are denoted by {$\mu'_\ell(\cdot \mid \boldsymbol{\theta}^{\mu'_\ell}_{\ell,t})$ and $Q'_\ell(\cdot \mid \boldsymbol{\theta}^{Q'_\ell}_{\ell,t})$}, respectively, where $\boldsymbol{\theta}^{Q'_\ell}_{\ell,t}$ and $\boldsymbol{\theta}^{\mu'_\ell}_{\ell,t}$ represent their parameters at $t$th time slot. Then the loss function of the {power allocation} network is 
\begin{align}\label{eq:critic_Loss}
	{ L_t({\bm\theta_{\ell,t}^{Q_\ell}})} = {(y_b-Q_\ell(\mathbf{o}_b,\mathbf{a}_{\ell,b}^{\rm CSI},\mathbf{a}_{\ell,b}^{\rm pow}|{\bm \theta}_{\ell,t}^{Q_\ell}))^2},
\end{align}
where
$y_b \triangleq r_{b}+\alpha Q_\ell'\big({\mathbf{o}'_b}, {\mu'_\ell({\mathbf{o}'_b} | \bm\theta^{\mu'_\ell}_{\ell,t})} \,\big|\, \bm\theta^{Q'_\ell}_{\ell,t}\big)$, where ${\mathbf{o}'_b}$ denotes the next state, $\mu_\ell^t({\mathbf{o}'_b} | \bm\theta^{\mu'_\ell}_{\ell,t})= \mathbf{a}_{b}'^{\rm CSI}$ is the next action provided by the target CSI estimation network, and $Q'_\ell({\mathbf{o}'_b}, \mu'({\mathbf{o}'_b} | \bm\theta^{\mu'_\ell}_{\ell,t}),\mathbf{a}_{b}'^{\rm pow} | \bm\theta^{Q'_\ell}_{\ell,t})$ represents the estimated $Q$ values by the target power allocation network.
 {The observation ${\mathbf{o}'_b}$ is formed from the next uplink pilots and is therefore not influenced by $\mathbf{a}_{\ell,t}$. The reward, however, compares the signal power and interference measured at slot $t$ with those of slot $t-1$, and the quantities measured at slot $t$ are produced by $\mathbf{a}_{\ell,t}$. The action thus affects future rewards, and the bootstrapped term $\alpha Q'_\ell(\cdot)$ captures this effect.}
 %
The gradients of the loss function with respect to $\bm\theta^{Q_\ell}_{\ell,t}$ is done using stochastic gradient descent and are obtained by differentiating it with respect to weights. Thus, the {power allocation} network parameter is updated as
\begin{equation}\label{eq:critic_weight}
\bm\theta^{Q_\ell}_{\ell,t} \leftarrow \bm\theta^{Q_\ell}_{\ell,t} + \eta \cdot \nabla_{\bm\theta^{Q_\ell}_{\ell,t}} L_t(\bm\theta^{Q_\ell}_{\ell,t}),
\end{equation}
where $\eta$ is a learning rate and $\nabla$ denotes the gradient operator. The loss function of the {CSI estimation} network is $J_t(\bm\theta_{\ell,t}^{\mu_\ell})$. The {CSI estimation} network gradients $\nabla_{\bm\theta^{\mu_\ell}_{\ell,t}} J_t(\bm\theta_{\ell,t}^{\mu_\ell})$ are the product of the CSI estimation network gradients with respect to the action, i.e., $\nabla_{\bm\theta^{\mu_\ell}_{\ell,t}} Q_\ell({\mathbf{o}_b}, \mathbf{a}_{\ell,t}^{\rm CSI},\mathbf{a}_{\ell,t}^{\rm pow} | \bm\theta^{Q_\ell}_{\ell,t})$, and the gradients of the action with respect to power allocation network parameters, i.e., $\nabla_{\bm\theta^{\mu_\ell}_{\ell,t}} \mu_\ell({\mathbf{o}_b}, \bm\theta^{\mu_\ell}_{\ell,t})$. Consequently, parameters of {CSI estimation} network network are updated as
\begin{equation}\label{eq:actor_net}
\begin{split}
\nabla_{\bm\theta^{\mu_\ell}_{\ell,t}} J_t(\bm\theta_{\ell,t}^\mu) \hspace{-0.1 cm} = \hspace{-0.1 cm} \nabla_{\bm\theta^{\mu_\ell}_{\ell,t}} Q_\ell({\mathbf{o}_b}, \mathbf{a}_{\ell,t}^{\rm CSI},\mathbf{a}_{\ell,t}^{\rm pow} | \bm\theta^{Q_\ell}_{\ell,t})   \\
\times \nabla_{\bm\theta^{\mu_\ell}_{\ell,t}} \mu_\ell({\mathbf{o}_b}, \bm\theta^{\mu_\ell}_{\ell,t})).
\end{split}
\end{equation}
\begin{equation}\label{eq:actor_weight}
\bm\theta^{\mu_\ell}_{{\ell,t}} \leftarrow \bm\theta^{\mu_\ell}_{\ell,t} + \eta \cdot \nabla_{\bm\theta^{\mu_\ell}_{\ell,t}} J_t(\bm\theta_{\ell,t}^{\mu_\ell}).
\end{equation}

\begin{figure}[t]
		\centering
		\includegraphics[width=8.8cm]{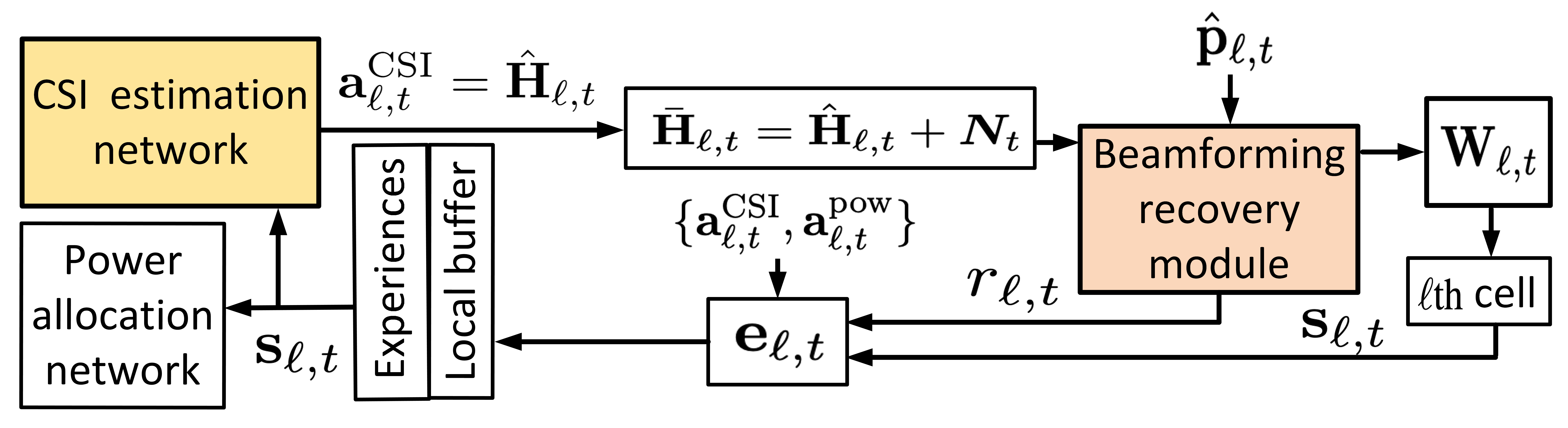}
		\caption{The block diagram of the proposed framework.} 
		\label{fig:OALF}
	\end{figure}

\begin{algorithm}
\caption{Proposed distibuted algorithm}
\begin{algorithmic}[1]\label{alg:alg2}
\STATE Initial parameters $\boldsymbol{\theta}^{Q_\ell}_{\ell,t}$, $\boldsymbol{\theta}^{\mu_\ell}_{\ell,t}$, $\boldsymbol{\theta}^{Q'_\ell}_{\ell,t}$, $\boldsymbol{\theta}^{\mu'_\ell}_{\ell,t}$, $\alpha$, $\eta$, $T$, and $\mathcal{D}$.
\STATE Initialize the environment and get initial observation.
\FOR{$t = 1, \dots, T$}
    \STATE Get the input state $\mathbf{s}_{\ell,t}$.
    \STATE Estimate actions according to current policy, i.e., $\mathbf{a}_{\ell,t}^{\rm CSI} = \mu_\ell({\mathbf{s}}_{\ell,t} \mid \boldsymbol{\theta}^{\mu_\ell}_{\ell,t})+\bm N_{t}$ and  $\mathbf{a}_{\ell,t}^{\rm pow} = Q_\ell(\mathbf{s}_{\ell,t} | \bm\theta^{Q_\ell}_{\ell,t})$.
    \STATE Given $\mathbf{a}_{\ell,t}^{\rm CSI}$ and $\mathbf{a}_{\ell,t}^{\rm pow}$, BS gets beamforming vector for all UEs as \eqref{eq:slrn_beamforming}, and finishes the downlink transmission. 
    \STATE BS calculate SLNR as \eqref{eq:slrn_reduced} and reward  based on~\eqref{eq:reward}.
    \IF{$t_0 \le t \le t_0 + \Delta t$}
        \STATE UEs feedback CSI for performance validation.
    \ENDIF
    \STATE  Observe the new state $\mathbf{s}_{\ell,t+1}$ and store transition $(\mathbf{s}_{\ell,t}, \mathbf{a}_{\ell,t}^{\rm CSI},\mathbf{a}_{\ell,t}^{\rm pow}, R_{\ell,t}, \mathbf{s}_{\ell,t+1})$ in $\mathcal{D}$.
    \STATE Sample a random tuple from $\mathcal{D}$,  $\langle \mathbf{o}_b, \mathbf{a}_{\ell,b}^{\rm CSI},\mathbf{a}_{\ell,b}^{\rm pow}, {r}_b, \mathbf{o}^\prime_b \rangle$.
    \STATE Update the power allocation network by~\eqref{eq:critic_Loss}.
    \STATE Update the CSI estimation network given by~\eqref{eq:actor_net}.
    \STATE Update the target networks by~\eqref{eq:actor_weight} and~\eqref{eq:critic_weight}.
\ENDFOR
\end{algorithmic}
\end{algorithm}

{
\begin{rem}
    In practical deployment, the replay memory and target networks are needed only during training and are therefore discarded, so that the online operation reduces to two forward passes through the CSI estimation and power allocation networks. The overhead at each BS is thus limited to storing these two networks and their inference cost.
    \end{rem}
    }   

\subsection{Preprocessing of Uplink Pilot Signals}\label{sec:preprocessing}
In this subsection, we describe the preprocessing required to obtain the uplink CSI from the received pilot signals. Let the set of uplink channel gain from $u_j$th UE in $j$th cell to $\ell$th BS as ${\mathbf{g}}_{j,\ell,u_j} = \{{g}_{j,\ell,1} \dots {g}_{j,\ell,m} \dots {g}_{j,\ell,M}\}$, {$m$ is showing} $m$th antenna of the $\ell$th BS. Let the pilot sequence for $u_j$th UE in $j$th cell be  $\bm{\phi}_{j,u_j} = [\phi_{j,u_j,1}, \dots, \phi_{j,u_j,k}, \dots, \phi_{j,u_j,\tau_p}]$. Here $\mathbf{\phi}_{j,u_j} \in \mathbb{C}^{\tau_p}$ and $||\bm{\phi}_{j,u_j}||^2 = \bm{\phi}_{j,u_j}\bm{\phi}_{j,u_j}^H = \tau_p$. The received $k$th pilot signal in the $m$th antenna of the $\ell$th BS is
\begin{equation}
    y_{\ell,m,k} = \sum_{j=1}^{L}\sum_{u_j=1}^{U_j} {g}_{j,\ell,m} \phi_{j,u_j,k} + z_{\ell,m,k}, 
\end{equation}
where $z_{\ell,m,k} \sim \mathcal{N}(0, \sigma_1^2)$ is the Gaussian noise with zero mean and variance $\sigma_1^2$. The $k$th pilot signal received in $\ell$th BS is
\begin{equation}\label{eq:pilot_signal} 
    \mathbf{y}_{\ell,k} = \sum_{j=1}^{L}\sum_{u_j=1}^{U_j} \mathbf{g}_{j,\ell,u_j} \phi_{j,u_j,k} + \mathbf{z}_{\ell,k}, 
\end{equation}
where $\mathbf{z}_{\ell,k} = [z_{\ell,1,k}, \dots, z_{\ell,M,k}]^T$. The elements of $\bm{\phi}_{j,u_j}$ are scaled by the uplink power $\sqrt{p_{u_j,j}}$ and then transmitted as
the signal. Thus, received pilot signal at the $\ell$th BS is
$\mathbf{Y}_\ell = [\mathbf{y}_{\ell,1}, \dots, \mathbf{y}_{\ell,\tau_p}]\in \mathbb{C}^{M 
\times\tau_p}$ and $\mathbf{Z}_\ell = [\mathbf{z}_{\ell,1}, \dots, \mathbf{z}_{\ell,\tau_p}]\in \mathbb{C}^{M 
\times\tau_p}$. We can write \eqref{eq:pilot_signal} as
\begin{equation}
\mathbf{Y}_\ell = 
{\mathbf{G}_{\ell,\ell} \mathbf{P}_\ell^{1/2} \bm{\Phi}_\ell^T} 
+ {\sum_{j \neq \ell} \mathbf{G}_{j,\ell} \mathbf{P}_j^{1/2} \bm{\Phi}_j^T} 
+ {\mathbf{Z}_\ell},
\end{equation}
where $\mathbf{\Phi}_\ell \in \mathbb{C}^ {\tau_p \times U_\ell}$ is the pilots sequence in $\ell$th cell, $\mathbf{P}_\ell$ is the diagonal matrix of pilot transmit powers of the UEs in $\ell$th cell, and {$\mathbf{G}_{\ell,\ell} = [\mathbf{g}_{\ell,\ell,1}, \dots, \mathbf{g}_{\ell,\ell,U_\ell}] \in \mathbb{C}^{M \times U_\ell}$} denotes the uplink CSI from all UEs to the $\ell$th BS. The $\ell$th BS performs pilot despreading by correlating the received pilot signal with the known pilot sequences, i.e., by right-multiplying $\mathbf{Y}_\ell$ with $\mathbf{\Phi}_\ell$, which yields
\begin{equation}
\mathbf{Y}_\ell \bm{\Phi}_\ell = 
\mathbf{G}_{\ell,\ell} \mathbf{P}_\ell^{1/2} (\bm{\Phi}_\ell^T \bm{\Phi}_\ell) 
+ \sum_{j \neq \ell} \mathbf{G}_{j,\ell} \mathbf{P}_j^{1/2} (\bm{\Phi}_j^T \bm{\Phi}_\ell) 
+ \mathbf{Z}_\ell \bm{\Phi}_\ell. \label{eq:ls_estimate22}
\end{equation}

We assume that the network employs a set of $\tau_p$ mutually orthogonal pilot sequences, which are reused across cells. Here
$\bm{\Phi}_\ell^T \bm{\Phi}_\ell = \tau_p \mathbf{I}_{U_\ell}$. {Let us} divide \eqref{eq:ls_estimate22} by $\tau_p$ and $\mathbf{P}_\ell^{1/2}$ to obtain the least-squares  estimate 
\begin{align}\label{eq:ls_estimate1}
&\tilde{\mathbf{Y}}_{\ell} 
= \frac{1}{\tau_p} \mathbf{Y}_\ell \bm{\Phi}_\ell (\mathbf{P}_\ell^{1/2})^{-1}  
\end{align}
This equation can be rewritten in a case-wise form based on whether the pilots are orthogonal, {i.e., $\bm{\Phi}_j^T \bm{\Phi}_\ell = 0$ or reused, i.e., $\bm{\Phi}_j^T \bm{\Phi}_\ell \neq 0$} as shown below.
\begin{equation}
\tilde{\mathbf{Y}}_{\ell} =
\begin{cases}
\mathbf{G}_{\ell,\ell} + \dfrac{1}{\tau_p} \mathbf{Z}_\ell \, \bm{\Phi}_\ell \mathbf{P}_\ell^{-1/2}, 
& \hspace{-0.9cm}\tau_p \ge \sum_{j=1}^{L} U_j, \\[3pt]
\begin{aligned}
\mathbf{G}_{\ell,\ell} 
&+ \sum_{j \neq \ell} \mathbf{G}_{j,\ell} \mathbf{P}_j^{1/2} (\bm{\Phi}_j^T \bm{\Phi}_\ell) \tau_p^{-1} \mathbf{P}_\ell^{-1/2} \\
&+ \dfrac{1}{\tau_p} \mathbf{Z}_\ell \, \bm{\Phi}_\ell \mathbf{P}_\ell^{-1/2}
\end{aligned}
& \hspace{-0.9cm}\tau_p < \sum_{j=1}^{L} U_j.
\end{cases}
\label{eq:ls_uplink_final}
\end{equation}
When $\tau_p \ge \sum_{j=1}^{L} U_j$, the estimate is noise limited, whereas for $\tau_p < \sum_{j=1}^{L} U_j$, pilot reuse introduces contamination. 

{\begin{rem}
This preprocessing is not strictly necessary, as the network could operate directly on the received pilot signals. However, correlating with the known pilot sequences reduces the input dimension from $M \times \tau_p$ to $M$ per UE without discarding information relevant to channel estimation, so the network converges faster with high  performance.
\end{rem}}

\subsection{Evaluating Interference Mitigation Efficiency}\label{sec:EPIS}
In this subsection, we examine the ability of the proposed distributed algorithm to suppress interference leakage to the neighboring BSs. In the $t$th time slot, each agent uses the estimated CSI and beamforming vectors from the previous time slot to calculate interference leakage and will be explained in Section~\ref{sec:PO}. Since the  interference leakage appears in the denominator of
the SLNR expression, a reduction in the interference
power indicates an improvement in SLNR and, consequently, effective interference mitigation. We frame this interference suppression evaluation as a hypothesis testing problem as follows
\begin{align}
     Z_t=  \frac{\mathbb{E}\big[|{\bm i}_{\ell,j,t}^{\rm Inter}|\big]}{\mathbb{E}\big[|{\bm i}_{\ell,j,t-1}^{\rm Inter}|\big]}
    \mathrel{\substack{H_0 \\ < \\ \geq \\ H_1}} 1,
\label{eq:combined_decision}
\end{align}
where the expectations in \eqref{eq:combined_decision} is the average inter-cell leakage power caused by the beamforming vectors associated with $U_\ell$ UEs served by the $\ell$th BS and will be explained in Section~\ref{sec:PO}. The expectation of the inter-cell leakage power serves as an estimator to evaluate the effectiveness of the proposed algorithm in suppressing signal leakage toward neighboring BSs. In summary, the hypothesis testing problem in \eqref{eq:combined_decision} assesses the confidence in the proposed algorithm by evaluating its ability to reduce leakage toward neighboring BSs. The data used for this hypothesis testing is given by
\begin{equation}
    {\bm i}_{\ell,j,t}^{{\rm Inter}} =
    \left\{
    I_{\ell,j,1,t}^{{\rm Inter}},
    I_{\ell,j,2,t}^{{\rm Inter}},
    \dots,
    I_{\ell,j,U,t}^{{\rm Inter}}
    \right\},
    \label{eq:b123}
\end{equation}
where ${\bm i}_{\ell,j,t}^{{\rm Inter}}$ represents the inter-cell leakage power generated by the beamforming vectors of the $\ell$th BS across all served UEs during the $t$th time slot.

\subsection{Novel Reward Function}\label{sec:DNRF}
The reward should reflect both signal maximization and interference leakage suppression relative to the previous time-slot. {We define the} reward function {as} 
\begin{align} \label{eq:reward}
    {r_{\ell,t}} =
        \begin{cases}
              \sum_{{u_\ell}=1}^{U_\ell}{\tilde{R}_{\ell,{u_\ell}}}, & \hspace{-4pt} \text{if} \;
            \mathbb{E}\big[|{\bm s}_{\ell,t}^{{\rm sig}}|\big]  >  \mathbb{E}\big[|{\bm s}_{\ell,t-1}^{{\rm sig}}|\big]  \; \text{and} \; \\ 
            & \hspace{-4pt} \;\;\; \mathbb{E}\big[|{\bm i}_{\ell,j,t}^{{\rm Inter}}|\big]  <  \mathbb{E}\big[|{\bm i}_{\ell,j,t-1}^{{\rm Inter}}|\big],\\
              -\Re, & \hspace{-4pt} \text{otherwise},
        \end{cases}      
\end{align}
where ${\bm s}_{\ell,t}^{{\rm sig}} = \left\{ S_{\ell, 1,t}, S_{\ell, 2,t} \dots, S_{\ell, U_\ell,t} \right\}$ denotes the signal power observed by UEs served by the $\ell$th BS during the $t$th time slot, $\Re$ is a positive constant that serves as a penalty, encouraging the agent to explore the environment. At each time step, the agent receives a reward when the expected signal power increases and the expected interference leakage decreases compared to the previous step; otherwise, a fixed penalty $-\Re$ is applied. 
This penalty can lead to sparse rewards during early training, but over time the agent learns to take actions that consistently satisfy these conditions, resulting in a stable learning and interference-aware policy. {Note that \eqref{eq:reward} serves as a learning signal rather than as the optimization objective itself, since the comparison with the preceding time slot indicates whether the policy is moving in a favorable direction, which is more informative during early training.}

\subsection{Practical Operations}\label{sec:PO}
In this subsection, we discuss how to estimate $\mathbb{E}\big[|{\bm s}_{\ell,t}^{{\rm sig}}|\big]$ and $\mathbb{E}\big[|{\bm i}_{\ell,j,t}^{{\rm Inter}}|\big]$ used in the proposed algorithm. In the $t$th time slot, each BS utilizes the CSIs and beamforming vectors of the previous time slot to measure the signal power and the inter-cell interference leakage power. The measured signal power and inter-cell interference leakage power for $u_\ell$th UE served by $\ell$th BS can be expressed as
\begin{align}\label{eq:serving_power}
S_{\ell, u_\ell,t}=|\mathbf{h}_{\ell, \ell, u_\ell,t-1}^{\mathrm{H}} \mathbf{w}_{\ell, u_\ell,t-1}|^{2},
\end{align}
\begin{align}\label{eq:intra_power}
I_{\ell, j, u_\ell,t}^{{\rm Inter}} = \sum_{j \neq \ell} \sum_{k_j \in \mathcal{U}_j}  |\mathbf{h}_{j,\ell,{k_j},t-1}^H\mathbf{w}_{\ell,{u_\ell},t-1}|^2.
\end{align}	
Using these power measurements, we can estimate $\mathbb{E}\big[|{\bm s}_{\ell,t}^{{\rm sig}}|\big]$ and $\mathbb{E}\big[|{\bm i}_{\ell,j,t}^{{\rm Inter}}|\big]$ used in the proposed algorithm 
\begin{align*}
\mathbb{E}\big[|{\bm s}_{\ell,t}^{{\rm sig}}|\big]
&= \frac{1}{U_\ell} \sum_{u_\ell=1}^{U_\ell} S_{\ell,u,t},
\qquad
\mathbb{E}\big[|{\bm i}_{\ell,j,t}^{{\rm Inter}}|\big]
= \frac{1}{U_\ell} \sum_{u_\ell=1}^{U_\ell} I_{\ell,j,u_\ell,t}^{{\rm Inter}}.
\end{align*}
As shown, $\mathbb{E}\big[|{\bm s}_{\ell,t}^{{\rm sig}}|\big]$, $\mathbb{E}\big[|{\bm i}_{\ell,j,t}^{{\rm Inter}}|\big]$, and the reward signal can be obtained without coordination or information sharing between BSs, making the solution fully compatible with asynchronous systems and enabling distributed operation.

\subsection{Dimension Reduction}\label{sec:DRT}
The matrix inversion required for computing the optimal beamforming in~\eqref{eq:slrn_beamforming} can be significantly simplified using the following proposition, which is adapted from prior results in interference channels~\cite{jorswieck2008complete, zhu2022learning}.

\textit{Proposition 1:}  
Suppose $M \ge U$, where $U=\sum_{j=1}^L U_j$, and that the channel vectors of all UEs are linearly independent. Then for a beamforming vector $\mathbf{w}_{\ell,u_\ell}$ for the $u_\ell$th UE in $\ell$th cell, there exist complex coefficients $\{\xi_{j,\ell,u}\}_{u=1}^{U}$ such that
\begin{equation}
\mathbf{w}_{\ell,u_\ell} = \sum_{j=1}^{L}\sum_{u_j=1}^{U_j} \xi_{j,\ell,u_j} {\mathbf{h}}_{j,\ell,u_j}.
\label{eq:slrn_prop}
\end{equation}

The proof follows similarly to~\cite{jorswieck2008complete} and is omitted. We have  %
%
$\boldsymbol{\xi}_{\ell} = [\xi_{\ell,1}, \dots, \xi_{\ell,U}]^T\in \mathbb{C}^{U\times 1}$.
Let set $\mathbf{w}_{\ell,u_\ell} = \hat{\mathbf{H}}_\ell \boldsymbol{\xi}_{\ell}$.
%
%
%
%
%
%
\begin{figure*}[!t]
\centering
\begin{equation}
\mathbf{v}_{\ell,u_\ell}^* = 
 \sqrt{p_{\ell,u_\ell}}\frac{\Big(\mathbf{I}_{U} + \frac{p_{\ell,u_\ell}}{N_0} \sum\limits_{k_\ell \in \mathcal{U}_\ell \setminus \{u_\ell\}} 
                \hspace{-0.3cm}\mathbf{c}_{\ell,\ell,k_\ell }\mathbf{c}_{\ell,\ell,k_\ell }^H + \frac{p_{\ell,u_\ell}}{N_0}\sum\limits_{j \neq \ell} \sum\limits_{k_j \in \mathcal{U}_j}  \mathbf{c}_{j,\ell,k_j}\mathbf{c}_{j,\ell,k_j}^H\Big)^{-1} \mathbf{c}_{\ell,\ell,u_\ell}}{\Big\|\Big(\mathbf{I}_{U} + \frac{p_{\ell,u_\ell}}{N_0} \sum\limits_{k_\ell \in \mathcal{U}_\ell \setminus \{u_\ell\}} 
                \hspace{-0.3cm}\mathbf{c}_{\ell,\ell,k_\ell }\mathbf{c}_{\ell,\ell,k_\ell }^H +\frac{p_{\ell,u_\ell}}{N_0} \sum\limits_{j \neq \ell} \sum\limits_{k_j \in \mathcal{U}_j}  \mathbf{c}_{j,\ell,k_j}\mathbf{c}_{j,\ell,k_j}^H\Big)^{-1} \mathbf{c}_{\ell,\ell,u_\ell}\Big\|} \quad {u_\ell \in \mathcal{U}_\ell}.
\label{eq:slrn_vk_opt}
\end{equation} 
\rule{\textwidth}{0.4pt}
    \end{figure*} 
Let the eigenvalue decomposition $\hat{\mathbf{H}}_\ell^H \hat{\mathbf{H}}_\ell = \mathbf{U}_\ell \boldsymbol{\Lambda}_\ell \mathbf{U}_\ell^H$, where $\mathbf{U}_\ell \in \mathbb{C}^{U\times U} $ is unitary matrix and $\boldsymbol{\Lambda}_\ell\in \mathbb{C}^{U\times U}$ is diagonal matrix. Let define new beamforming vector $\mathbf{v}_{\ell,u_\ell} = \boldsymbol{\Lambda}_\ell^{1/2} \mathbf{U}_\ell^H \boldsymbol{\xi}_{\ell}$ and the new channel vector 
$\mathbf{c}_{\ell,\ell,u_\ell} = \boldsymbol{\Lambda}_\ell^{-1/2} \mathbf{U}_\ell^H \hat{\mathbf{H}}_\ell^H \mathbf{h}_{\ell,\ell,u_\ell}$. Then the $\gamma_{\ell,u_\ell}^{\rm SLNR}$ becomes
\begin{equation}
\begin{aligned}\label{eq:slrn_reduced} 
    \gamma_{\ell,u_\ell}^{\rm SLNR}  &= \hspace{-0.15cm}
    \frac{
        |\mathbf{c}_{\ell,\ell,u_\ell}^H \mathbf{v}_{\ell,u_\ell}|^2
    }{
        N_0 
        +  \hspace{-0.3cm}\sum\limits_{k_\ell \in \mathcal{U}_\ell \setminus \{u_\ell\}}
            \hspace{-0.5cm}|\mathbf{c}_{\ell,\ell,k_\ell}^H \mathbf{v}_{\ell,u_\ell}|^2
        + \sum\limits_{j \neq \ell} \sum\limits_{k_j \in \mathcal{U}_j}
            |\mathbf{c}_{j,\ell,k_j}^H \mathbf{v}_{\ell,u_\ell}|^2
    }.
    \end{aligned}	
    \end{equation}
    
    The optimization problem can then be rewritten as        \begin{align}
            \min_{\{p_{\ell,{u_\ell}}, \mathbf{v}_{\ell,{u_\ell}}\}} \quad & 
           \prod_{{u_\ell}=1}^{U_\ell} \Bigg[ 
            \frac{N_0}{|\mathbf{c}_{\ell,\ell,{u_\ell}}^H\mathbf{v}_{\ell,{u_\ell}}|^2} p_{\ell,{u_\ell}}^{-1} 
            + \notag \\[4pt]
            & 
            \frac{\displaystyle {\hspace{-0.3cm}\sum\limits_{k_\ell \in \mathcal{U}_\ell \setminus \{{u_\ell}\}} 
                    \hspace{-0.3cm}|\mathbf{c}_{\ell,\ell,k_\ell }^H\mathbf{v}_{\ell,{u_\ell}}|^2+ \sum\limits_{j \neq \ell} \sum\limits_{k_j \in \mathcal{U}_j}  |\mathbf{c}_{j,\ell,k_j}^H\mathbf{v}_{\ell,{u_\ell}}|^2} }
            {|\mathbf{c}_{\ell,\ell,{u_\ell}}^H\mathbf{v}_{\ell,{u_\ell}}|^2} 
            \Bigg] \notag \\
            \text{s.t.} \quad & 
            \sum_{{u_\ell}=1}^{U_\ell} p_{\ell,{u_\ell}} \le P_\ell. \label{eq:alt_opt}
        \end{align}

The channel vector $\mathbf{c}_{\ell,\ell,u_\ell}$ have dimension $U\times 1$, reducing the inversion size in the optimal beamformer in \eqref{eq:slrn_vk_opt} from $M \times M$ to $U \times U$. Although dimension reduction decreases the size of the matrix to be inverted, it introduces additional matrix multiplications and an eigenvalue decomposition. Both matrix inversion and eigen-decomposition have computational complexity comparable to that of matrix multiplication as shown in ~\cite{demmel2007fast}. For an  $n \times n$ matrix, the best-known complexity is $O(n^{2.376})$~\cite{cormen2022introduction}. Therefore the gain is most significant when $M \gg U$ as shown by the simulation results in Section~\ref{sec:intro}.

{\begin{rem}
        $M \geq U$ concerns only the dimension reduction step. When this condition is not satisfied, the beamformer is recovered in the full $M$-dimensional space and only the computational saving is forgone. The condition is rarely restrictive in practice, as only the neighboring UEs contributing significant leakage need be retained.
         \end{rem}}

\section{Simulation Setup and Performance Measures} \label{sec:SSPM}

\subsection{Simulation Details and Algorithms Comparison}\label{sec:Setup}
\subsubsection{Simulation Details}
We consider a multi-user multi-cell cellular network with hexagonal geometry. Two frequency-selective channel models are used for performance evaluation. The first is the clustered delay line (CDL) channel defined in the 3GPP 5G New Radio standard \cite{3gpp.38.300_,bjornson2017massive}, which models multipath propagation through delayed clusters with angular spreads; the maximum Doppler frequency is set to 12.5 Hz, which implies that the channel is time-varying. 
The second is a standard Gaussian channel. The Zadoff–Chu sequences \cite{chu2022deep} are used as pilot signals. The system bandwidth is set to 20 MHz and the carrier frequency to 2.6 GHz. Each BS location is fixed and the transmit power is set to 46~dBm. The simulation includes $ d_o= 20$ meters and $\beta=3$. 

In our experiments, the learning rate for both the CSI estimation and the power allocation networks is set to $10^{-3}$. The discount factor $\alpha$ is set to 0.99. The Adam optimizer is used, and the networks have two hidden layers with 56 neurons each, using ReLU activation functions. We train the DRL network with a replay buffer size of $10^5$. To ensure smoother and more reliable performance comparisons, the sum-rates and losses shown in the figures are averaged using a moving window of 200 training steps. {We choose $\Re = -5$, because a smaller value is too weak to discourage constraint violations while a larger one makes the agent overly cautious, leading to a suboptimal policy.} All simulations are conducted using TensorFlow 1.14.0 and python 3.7.

\subsubsection{Algorithms Comparison}
\begin{itemize}
    \item {{SLNR-DRL (proposed)}}:  This is the proposed multi-agent DRL algorithm explained in Section~\ref{sec:Proposed_framework}.
    \item {SINR-DRL}: In this approach, beamforming is optimized using DRL, where the learning process is guided by an SINR-based reward, as proposed in \cite{chu2022deep}.
    \item {DL algorithms}: Two baselines are considered: {DL model 1}, a precoding network emulating WMMSE \cite{hu2020iterative}; and {DL model 2}, a CSI estimator using known pilot density and CSI statistics \cite{bai2019deep}.
    
     \item \textit{WMMSE}: Different WMMSE beamforming method:
\begin{itemize}
\item WMMSE (Perfect CSI): Beamforming using perfect CSI \cite{nguyen2014mmse}.
\item WMMSE (Proposed CSI): Beamforming using CSI estimated from the proposed CSI estimation network.
\item WMMSE (MMSE CSI): Beamforming using MMSE-estimated CSI \cite{liao2019deep}.
\end{itemize}

    \item Zero-gradient (ZG): An iterative distributed beamforming method using the zero-gradient condition with only local CSI \cite{choi2012distributed}.
\end{itemize}

\subsection{Performance Measures}\label{sec:Performance_Measures}

\begin{itemize}
\item {\textbf{Coverage}}:  It is a measure of how far or wide a signal can reach. To evaluate this, we use the complementary cumulative distribution function (CCDF) of SINR for all UEs in all cells, as presented in \cite{dahal2025selective}. We tracked SINR for UEs served by each BS, performed several experiments, and plot the CCDF to illustrate coverage.

    \item {\textbf{Sum-rate}}:  We evaluate the
average network sum-rate at each training time step as
\begin{align}\label{eq:Sum_rate__}
		{{R_{\rm sum}^{[t]}}}   = {\dfrac{1}{L\sum_{\ell=1}^{L} U_\ell}\sum_{\ell = 1 }^L\sum_{u_\ell=1}^{U_\ell} \log_2(1+\zeta_{\ell,u_\ell}^{[t]})},
		\end{align} 
        {where $\zeta_{\ell,u_\ell}^{[t]}$ is the effective SINR of the $u$th UE served by the $\ell$th BS at the $t$th time step. Note that while the agent is trained using the SLNR-based surrogate objective in \eqref{eq:surrogate_SLNR}, the sum-rate reported in \eqref{eq:Sum_rate__} is evaluated from the SINR measured at the UEs, so that all reported performance reflects the achievable rate rather than the surrogate.}

\item {\textbf{NMSE}}: To evaluate the CSI estimation accuracy, we compute the normalized mean-squared-error (NMSE) at each BS. 
Specifically, the NMSE at the $\ell$th BS at $t$th time step  within a feedback interval $[t_0, t_0+\Delta t]$ is defined as
\begin{equation}
\text{NMSE}_{\ell,t} = \frac{L_{\ell,t}^{\rm CSI}}{\frac{1}{M  U_\ell} \|\mathbf{H}_{\ell,t}^{\rm loc}\|_F^2}, 
t_0 \leq t \leq t_0+\Delta t.
\end{equation}
Different feedback intervals are used to compute the NMSE over time steps.

    \item{\textbf{Hypothesis testing}}: 
We use the hypothesis test in \eqref{eq:combined_decision} to evaluate the convergence and interference suppression performance of the proposed algorithm. The null hypothesis $H_0$ indicates that the expected interference at the $t$th time step is lower than at the previous time step, signifying successful interference reduction. Conversely, the alternative hypothesis $H_1$ indicates that interference does not decrease, suggesting that the current policy fails to further suppress interference.

\end{itemize}

\begin{figure}[t]
    \centering
    \includegraphics[width=0.34
    \textwidth]{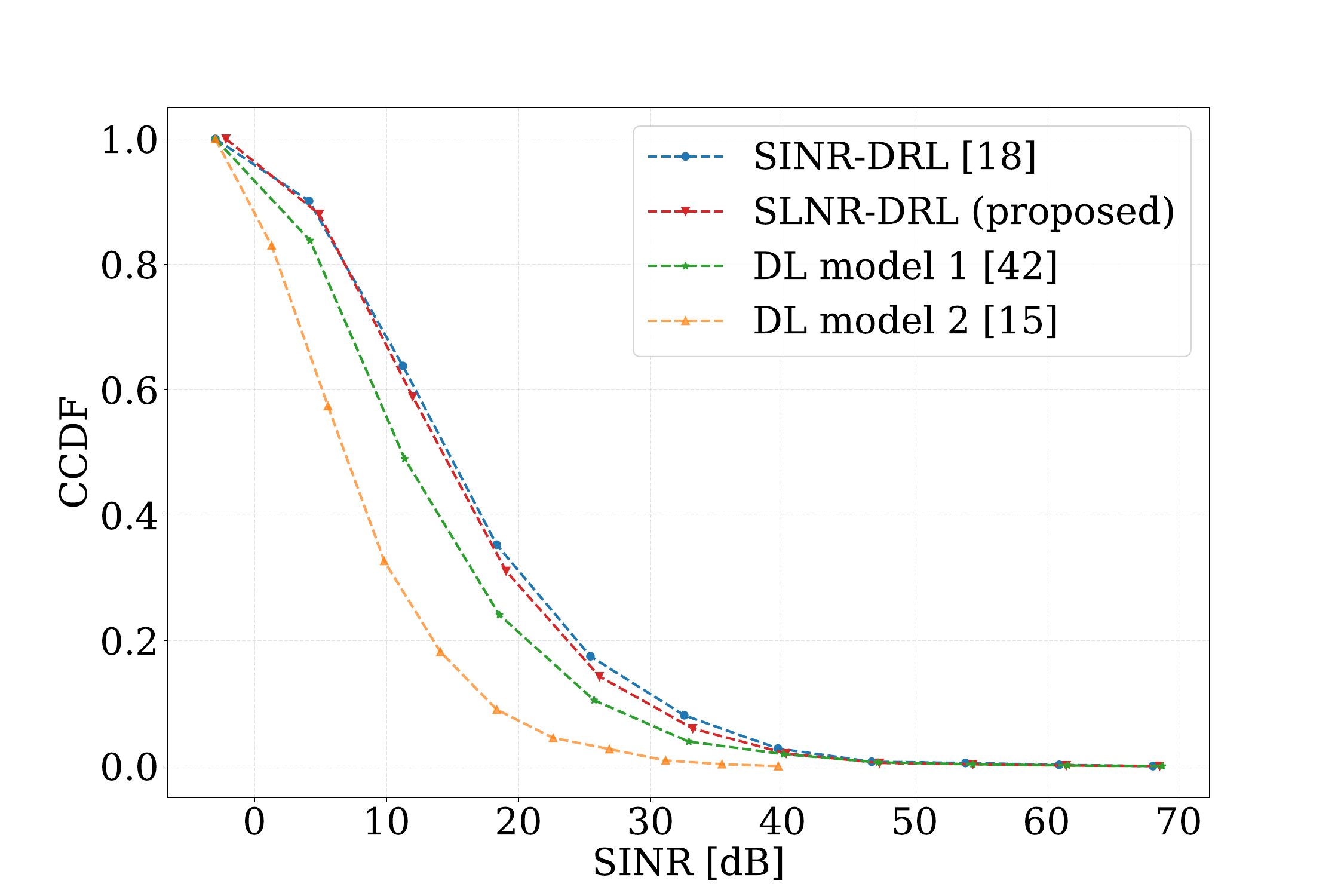}
    \caption{Coverage performance of learning algorithms.}
    \label{fig:cmpSNRR61}
\end{figure}

\begin{figure}[t]
    \centering
    \includegraphics[width=0.48\textwidth]{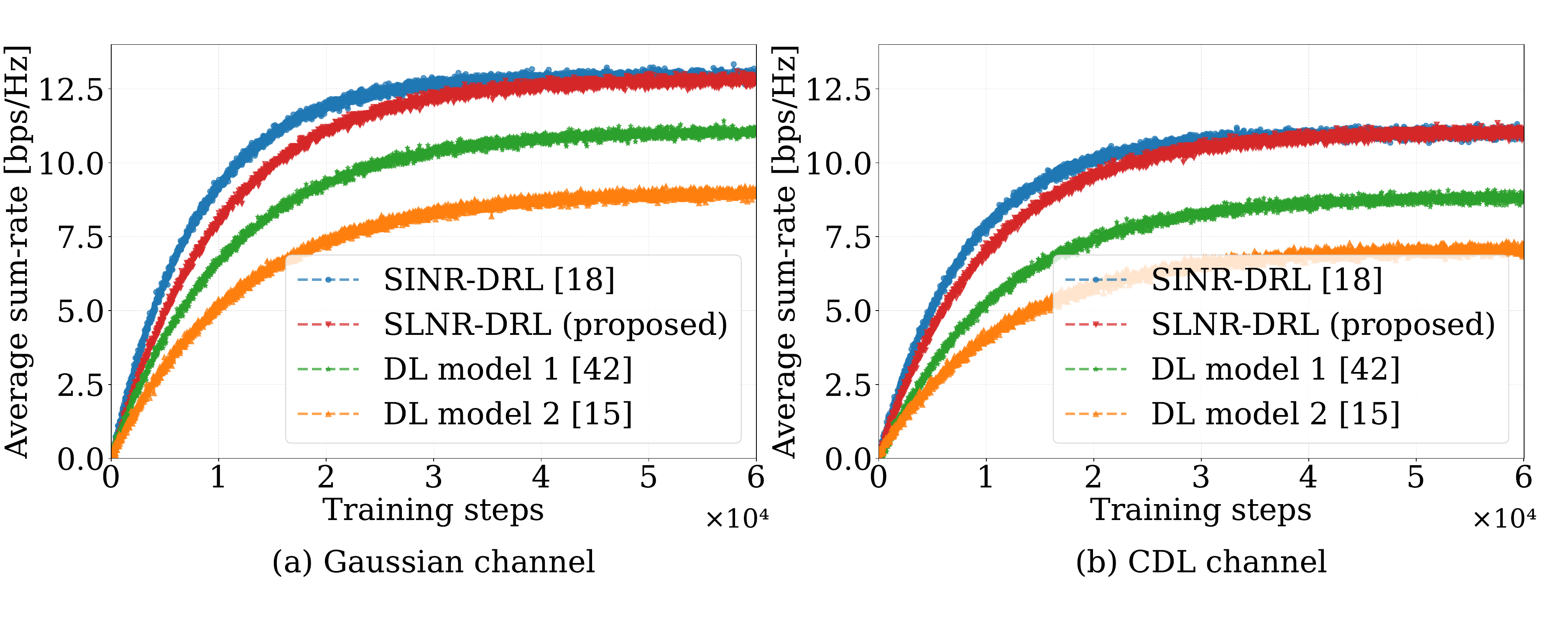}
    \caption{Average sum-rate of learning algorithms}
    \label{fig:cmpSNRR}
\end{figure}

\section{Numerical Results And Comparisons} \label{sec:intro}
\subsection{Proposed Algorithm Versus Learning Algorithms}
We compare the performance of the proposed algorithm with different learning algorithms in Fig.~\ref{fig:cmpSNRR61} and Fig.~\ref{fig:cmpSNRR}. In Fig.~\ref{fig:cmpSNRR61}, the CCDF of SINR achieved by all UEs is plotted; SINR-DRL and the DL baselines are based on SINR, whereas the proposed algorithm uses {the deterministic equivalent of SLNR, evaluated in terms of SINR as in~\cite{liu2025coordinated}}. The proposed method consistently achieves higher SLNR values and performs close to the SINR-based DRL baseline. For example, UEs achieve SLNR $> 20$ dB in 30\% of the instances with the proposed method, while DL model 1 and DL model 2 reach only about 22\% and 8\%, corresponding to improvements of approximately 36\% and $3.7\times$, respectively. The lower performance of the DL models is mainly due to their fixed supervised mapping, which cannot effectively adapt to the dynamic multi-cell environment.

In Fig.~\ref{fig:cmpSNRR}, we illustrate the average sum-rate versus training steps under both Gaussian and CDL channels. Under the Gaussian channel, the proposed method converges within approximately $4\times10^4$ training steps and achieves a steady-state sum-rate of nearly $12.5$~bps/Hz. In comparison, the SINR-DRL algorithm stabilizes around $12.8$~bps/Hz, corresponding to a performance difference of approximately $4\%$. The performance gap becomes more pronounced when compared with the supervised DL baselines. DL model~1  converges to approximately $10.9$~bps/Hz, representing a $15\%$ reduction relative to the proposed approach, while DL model~2  saturates near $8.7$~bps/Hz, corresponding to a degradation of nearly $32\%$. In addition, the proposed algorithm attains $90\%$ of its final performance in the first $1.8\times10^4$ training steps, whereas the DL baselines require more than $3\times10^4$ steps to stabilize, demonstrating faster convergence and improved performance.

In the CDL channel, all methods suffer performance degradation due to spatial correlation and multipath propagation. {It is worth mentioning that a similar performance gap between the Gaussian and CDL channels is  reported in Fig.~8 of~\cite{chu2022deep}.}  The proposed algorithm achieves a steady-state sum-rate of approximately $11.2$~bps/Hz, while SINR-DRL converges around $11.8$~bps/Hz. In contrast, DL model~1 and DL model~2 achieve roughly $8.8$~bps/Hz and $7.2$~bps/Hz, corresponding to performance losses of about $21\%$ and $36\%$, respectively, relative to the proposed algorithm. DL models fail because their supervised structure lacks adaptive interaction, limiting the generalization to varying interference.

{Under estimated CSI, the closed-form baselines achieve 8.12~bps/Hz (local SLNR \cite{sadek2007leakage}) and 7.62~bps/Hz (local regularized zero-forcing \cite{peel2005vector}), the gap reflecting that only the former accounts for leakage toward neighboring cells. SINR-DRL reaches 8.81~bps/Hz despite requiring backhaul CSI exchange, as the exchanged information is periodic and therefore outdated between updates, yielding a delayed and noisy reward signal that slows policy learning. The proposed SLNR-DRL instead attains 12.41~bps/Hz from a reward that is computable locally and instantaneously, using purely local information.}

\subsection{Proposed Algorithm Versus Non-Learning Algorithms}
We compare the performance of the proposed algorithm with non-learning algorithms in Fig.~\ref{fig:cmpSNRR2}, showing the average sum-rate versus training steps under Gaussian and CDL channel. The WMMSE algorithm with perfect CSI provides a  upper-bound performance of approximately $13.1$~bps/Hz. The performance gap between the proposed method and WMMSE (Perfect CSI) is therefore around $2\%$, indicating that the proposed method closely approaches the baseline.
When CSI estimation errors are introduced, WMMSE exhibits noticeable degradation. Specifically, WMMSE with proposed CSI converges to roughly $10$~bps/Hz, corresponding to about a $22\%$ loss compared to the proposed algorithm. The degradation becomes more severe for WMMSE with MMSE-based CSI, which stabilizes near $8.8$~bps/Hz, resulting in approximately a $31\%$ performance gap. The ZG scheme relies solely on local CSI and does not account for the leakage channel, which results in lower performance. Moreover, the proposed algorithm reaches $90\%$ of its final performance within the first $1.8\times10^4$ training steps, demonstrating fast convergence while maintaining robustness against CSI imperfections.

\begin{figure}[t]
    \centering
    \includegraphics[width=0.48\textwidth]{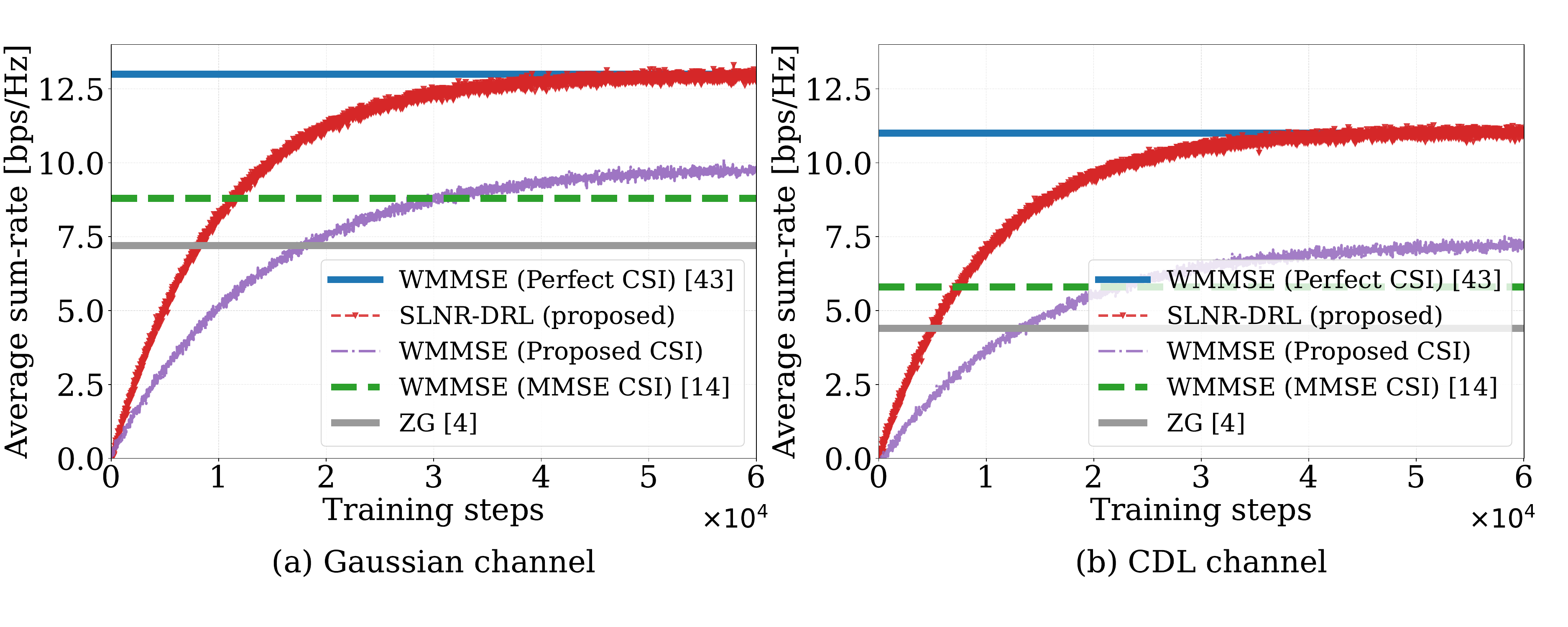}
    \caption{Average sum-rate of non-learning algorithms}
    \label{fig:cmpSNRR2}
\end{figure}

\begin{table}[tbp]
\caption{Achievable sum-rate  relative to WMMSE with perfect CSI for a two-cell network with $M=16$.}
\label{tab:rr}
\centering
\footnotesize
\setlength{\tabcolsep}{3pt}
\begin{tabular}{|c|c|c|c|c|}
\hline
\makecell{$r_o$ \\ (m)} 
& \makecell{SLNR-DRL \\ (proposed)(\%)} 
& \makecell{SINR-DRL\\ (\%)} 
& \makecell{DL (Model 1) \\ (\%)} 
& \makecell{WMMSE \\ (MMSE CSI)(\%)} \\
\hline
0   & 99.03 & 99.52 & 70.90 & 66.73 \\
10  & 97.56 & 98.73 & 69.21 & 62.18 \\
50  & 97.27 & 98.34 & 66.80 & 59.96 \\
100 & 97.64 & 98.23 & 61.81 & 59.84 \\
\hline
\end{tabular}
\end{table}

In the CDL channel, spatial correlation and structured multipath reduce achievable rates for all schemes. The  WMMSE with perfect CSI achieves around $11.9$~bps/Hz, yielding a small performance difference of about $6\%$. This shows that the proposed algorithm performs close to the benchmark.
However, under imperfect CSI conditions, WMMSE performance is lower. WMMSE with proposed CSI achieves approximately $7.4$~bps/Hz, corresponding to a $33\%$ loss relative to the proposed algorithm. Similarly, WMMSE with MMSE CSI stabilizes near $5.6$~bps/Hz, resulting in nearly a $50\%$ degradation. The performance gap between the proposed method and WMMSE under imperfect CSI increases significantly in the CDL environment, highlighting the sensitivity of traditional WMMSE optimization to CSI inaccuracies.

The WMMSE algorithm assumes accurate CSI for effective interference management and iterative weight updates. While it performs near-optimally under perfect CSI, its performance deteriorates substantially when channel estimation errors are present. This sensitivity is amplified CDL channel, where spatial correlation further impacts estimation accuracy.
In contrast, the proposed SLNR-based formulation inherently accounts for interference leakage in its objective function. By directly balancing desired signal power against interference generation, it achieves more stable performance under imperfect CSI conditions.
Although WMMSE with perfect CSI serves as a theoretical upper bound, the proposed method achieves comparable performance under practical CSI imperfections. 

{ 
Under CDL propagation, channel energy is concentrated in a few angular clusters, reducing the effective spatial degrees of freedom available to serve UEs on independent streams \cite{3gpp38901,bjornson2017massive}. Consequently, all algorithms, whether learning-based or conventional, experience a performance degradation relative to the Gaussian channel model.

}

\subsection{Robustness}
Let $r_o$ denote the radius of an exclusion region around the cell center, such that UEs are located outside this region within their respective cells. This shifts UEs toward the cell edges, where inter-cell interference leakage power becomes more significant due to increased cell overlap. As $r_o$ increases from $0$ to $100$~m, the achievable sum-rate of all algorithms slightly decreases due to the stronger inter-cell interference leakage experienced by edge UEs. For example, the proposed algorithm achieves $99.03\%$, $97.56\%$, $97.27\%$, and $97.64\%$ of the WMMSE performance with perfect CSI for $r_o=0$, $10$, $50$, and $100$~m, respectively. Similarly, the SINR-based DRL approach attains between $98.23\%$ and $99.52\%$ of the reference performance. In contrast, the DL model 1 exhibits a noticeable performance degradation, achieving only $61.81\%\!-\!70.90\%$, while WMMSE with MMSE CSI achieves approximately $59.84\%\!-\!66.73\%$, highlighting the impact of imperfect CSI and the limitations of supervised learning in strong interference leakage scenarios. These evaluations under varying overlap conditions highlight the robustness of the proposed algorithm.

\begin{figure}[t]
    \centering
   \includegraphics[width=0.48\textwidth]{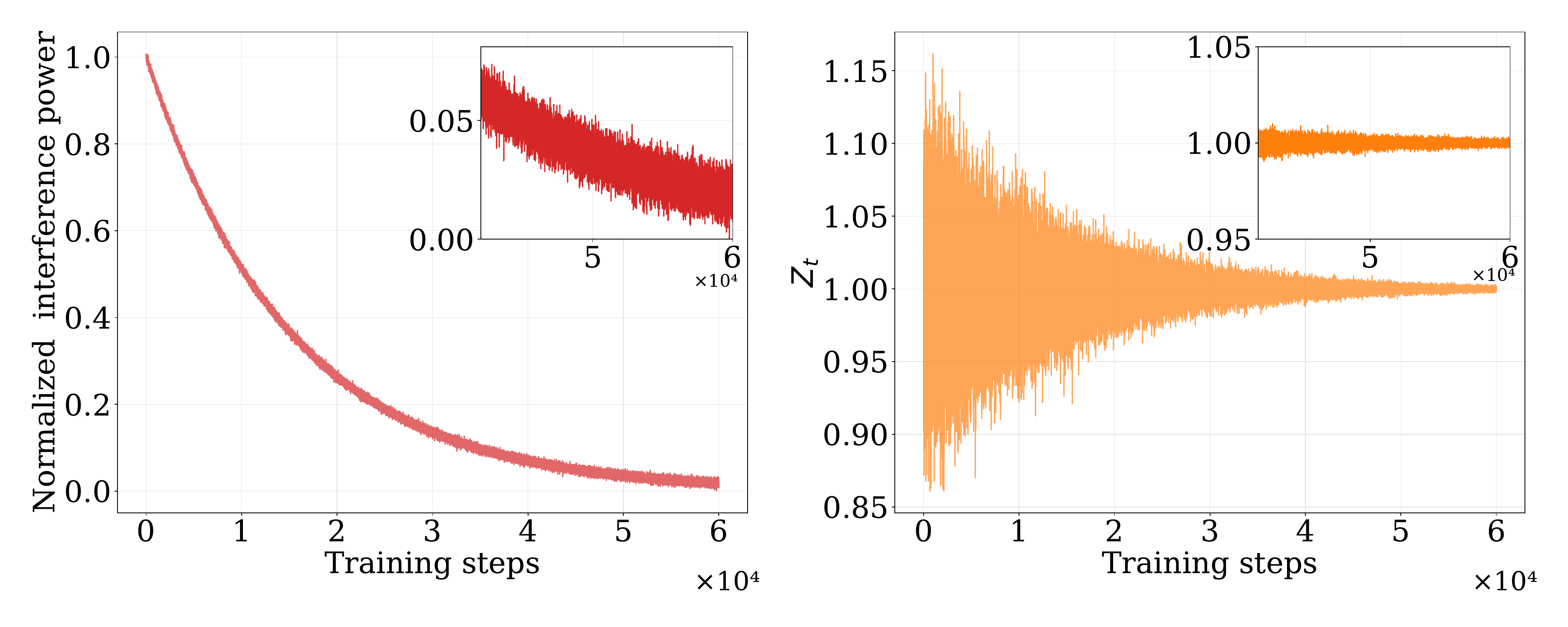} 
    \caption{Convergence of inter-cell leakage and $Z_t$, validating interference suppression via hypothesis testing.}
    \label{fig:cmpSNRR5}
\end{figure}

\begin{figure}[t]
    \centering
    \includegraphics[width=0.34
    \textwidth]{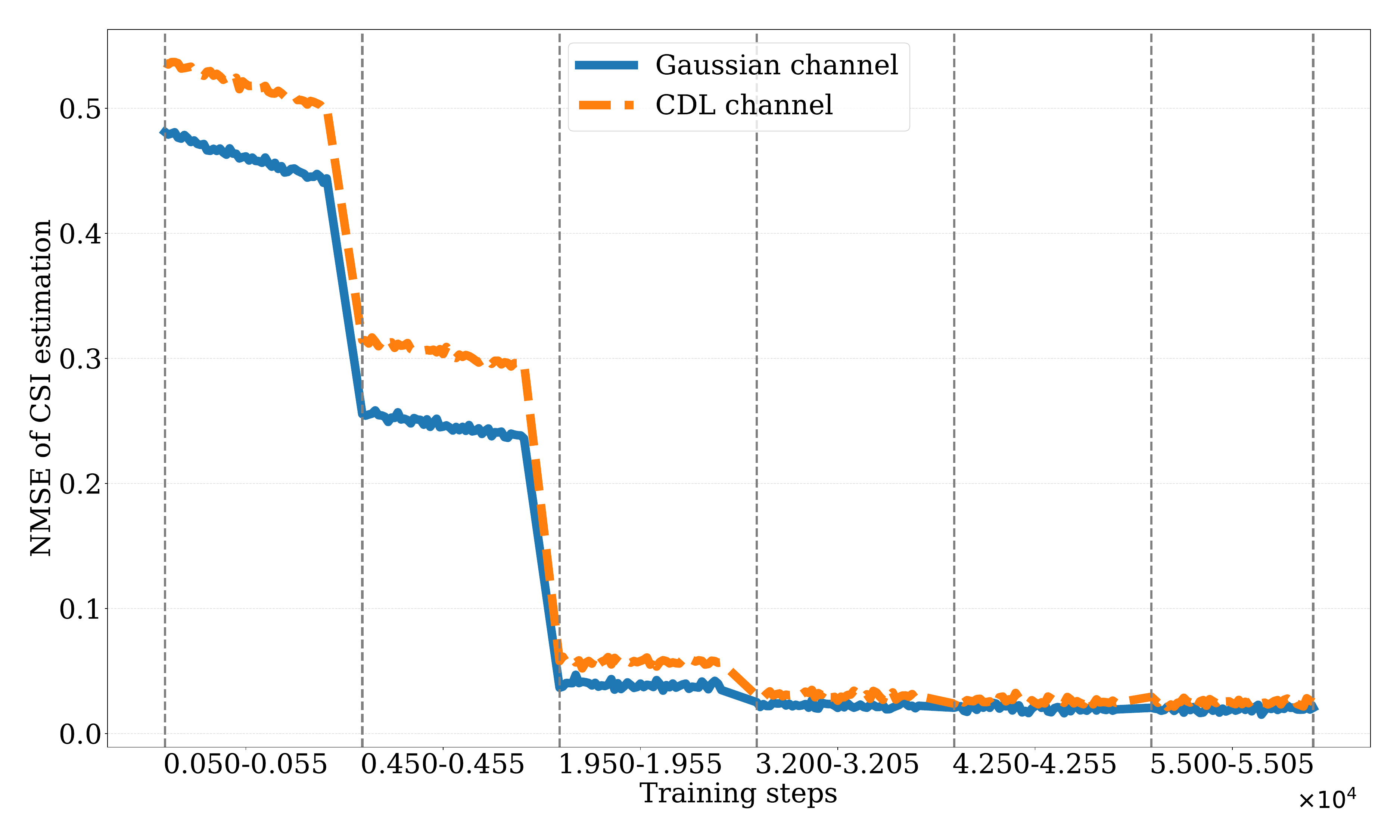}
    \caption{NMSE vs. training steps of the proposed algorithm.}
    \label{fig:cmpSNRR3}
\end{figure}

\subsection{Convergence and Hypothesis Testing Results}
%
In Fig.~\ref{fig:cmpSNRR5}, the convergence behavior of the proposed algorithm is illustrated in terms of inter-cell leakage interference and the statistical validation metric $Z_t$. The left subplot in Fig.~\ref{fig:cmpSNRR5} shows the normalized inter-cell interference power versus training steps. The interference decreases monotonically and reaches approximately $0.02$ after the $6\times10^4$ training steps, corresponding to a nearly $98\%$ reduction in leakage. The zoomed-in view indicates that interference stabilizes within $[0.02,0.05]$, confirming the convergence of the learned policy.

The top-right subplot in Fig.~\ref{fig:cmpSNRR5} illustrates the evolution of the hypothesis testing statistic $Z_t$. To produce these curves, we use \eqref{eq:combined_decision}, in which
  $H_0: Z_t < 1$ indicates decreasing interference, whereas $H_1: Z_t \geq 1$ indicates no reduction. During the early stages of training, $Z_t$ fluctuates between $0.85$ and $1.15$, reflecting exploratory behavior. As training progresses, these fluctuations decrease, and $Z_t$ converges toward $1$, stabilizing after approximately $4\times10^4$ steps. This behavior confirms the convergence of the interference suppression process and the learned policy.

\subsection{Performance of CSI Estimation  and Dimension Reduction}
In Fig.~\ref{fig:cmpSNRR3}, we show the NMSE of local CSI estimation during training for different feedback intervals under Gaussian and CDL channels. In the initial stage, the NMSE is relatively high, around $0.48$ for the Gaussian channel and $0.53$ for the CDL channel. As training progresses, the NMSE decreases, reflecting the improvement in the accuracy of CSI estimation. Approximately around $2\times10^4$ training steps, the NMSE is approximately $0.05$ for the Gaussian channel and $0.06$ for the CDL channel. After the $3\times10^4$ training steps, the NMSE stabilizes further near $0.02$ for both channel models, indicating accurate estimation of CSI. The slightly higher NMSE for the CDL channel is expected due to its multipath propagation characteristics and increased channel variability.

We evaluate the power allocation at the $\ell$th BS using $L_{\ell,t}^{\rm Pow}$ over four training intervals, as shown in Table~\ref{tab:MSE_Power}, where the intervals are scaled by $\times 10^4$. The loss decreases from 0.60 to 0.35, 0.08, and 0.01, indicating convergence of the predicted powers toward the optimal solution.

We evaluate the training time of the proposed algorithm using the dimension reduction method described in Section~\ref{sec:DRT}. As shown in Table~\ref{tab:training_time}, dimension reduction decreases the training time from $80.98\%$ for $6$ UEs to $42.98\%$ for $20$ UEs while maintaining near-optimal performance. For a small number of UEs, reducing the matrix inversion dimension significantly accelerates training, whereas the relative benefit is lower for larger numbers of UEs due to additional operations such as eigenvalue decomposition and matrix multiplications. {In dense deployments, where the aggregate user dimension 
approaches $M$, the reduced matrix is nearly as large as the 
original $M \times M$ matrix, making inversion savings marginal 
and offset by additional operations.}

\begin{table}[t]
\centering
\caption{Average $L_{\ell,t}^{\rm Pow}$ over different intervals $(\times 10^4)$.}
\begin{tabular}{|c|c|c|c|c|}
\hline
Time interval & 0.05--0.055 & 0.45--0.455 & 3.20--3.205 & 5.50--5.505 \\
\hline
Avg. $L_{\ell}^{\rm Pow}$ & {0.60} & 0.35 & 0.08 & 0.01 \\
\hline
\end{tabular}
\label{tab:MSE_Power}
\end{table}

\begin{table}[t]
\centering
\caption{Training time comparison of the proposed algorithm with dimension reduction for $M = 32$.}
\label{tab:training_time}
\setlength{\tabcolsep}{6pt}
\renewcommand{\arraystretch}{1.3}
\begin{tabular}{|c|c|c|c|}
\hline
\diagbox{Proposed algorithm}{No. of UEs} 
 & $6$ & $12$  & $20$ \\
\hline
Dimension reduction (Section~\ref{sec:DRT}) (\%)  
 & 80.98 & 62.86 & 42.98 \\
\hline
Performance retention (\%) 
 & 99.2 & 98.7 & 97.9 \\
\hline
\end{tabular}
\label{tab:DRED}
\end{table}

\subsection{Computational Complexity Analysis}
This subsection provides an approximate computational complexity analysis. We focus on the $\ell$th cell. For stochastic policy gradient–based algorithms, the complexity of parameter updates is $\mathcal{O}(mn)$ per time step, where $m$ and $n$ denote the action dimension and the number of policy parameters, respectively \cite{silver2014deterministic}. Let $I$, $h_1$, $h_2$, and $O$ denote the sizes of the input layer, the first hidden layer, the second hidden layer, and the output layer of the CSI estimation network, respectively. Since the actor estimates CSI for both serving and neighboring cell UEs, its output dimension is $N_{\mathrm{CSI}} = 2 \times U \times M$, accounting for the real and imaginary parts. The power allocation network outputs the power levels for UEs in the $\ell$th cell, and its output dimension is $N_{\mathrm{Pow}} = U_\ell$. 

The total number of parameters in the CSI estimation network is $|\bm\theta_{\ell,t}^{\mu_\ell}| = I + h_1 + h_2 + O$. Since the power allocation network has a similar structure to the CSI estimation network, the number of parameters in the power allocation network is $|\bm\theta^{Q_\ell}_{\ell,t}| = I + h_1 + h_2 + O + N_{\mathrm{CSI}}$. Therefore, the total parameter size of the proposed algorithm is $(2 U M+U_\ell) (I + h_1 + h_2 + O) + U_\ell N_{\mathrm{CSI}}$, and the corresponding computational complexity can be approximated as $\mathcal{O} \big((U M+U_\ell) (I + h_1 + h_2 + O) + U_\ell N_{\mathrm{CSI}}) \big)$. We compare the computational complexity of the proposed algorithm with the benchmarks in \cite{bai2019deep,hu2020iterative}. The complexity in \cite{bai2019deep} is $\mathcal{O}(h_s^2 n_l I)$, where $h_s$ and $n_l$ denote the size and number of hidden layers, respectively, with $h_s \gg I$. The complexity in \cite{hu2020iterative} is $\mathcal{O}\Big((U M)^{2.37} + \sum_{l=1}^{L_c} s_l^2 c_l^2\Big)$, where $L_c$ is the number of convolutional layers, and $s_l$ and $c_l$ denote the kernel size and number of channels in each layer, respectively. The proposed algorithm exhibits lower complexity than \cite{bai2019deep} and is competitive with \cite{hu2020iterative}.

To further illustrate the computational complexity, we analyze the number of floating point operations (FLOPs) required for parameter updates. The number of FLOPs of the proposed algorithm are determined by the CSI estimation and power allocation networks. Specifically, the FLOPs of the CSI estimation and power allocation networks are given by $\mathrm{FLOP}_{CSI} = I h_1 + h_1 h_2 + h_2 N_{\mathrm{CSI}}$, and $\mathrm{FLOP}_{Pow} = Ih_1 + h_1 (h_2+N_{\mathrm{CSI}}) + h_2N_{\mathrm{Pow}}$, respectively. Hence, the total number of FLOPs for the proposed algorithm is
$\mathrm{FLOP}_{\mathrm{Joint}} = \mathrm{FLOP}_{CSI} + \mathrm{FLOP}_{Pow}$. Under the  setup ($M=16$, $U_\ell=12$, $h_1 = h_2 = 56$), the number of FLOPs required for updates in the proposed algorithm is approximately 0.3321 GFLOPs.

{The WMMSE algorithm \cite{shi2011iteratively} requires $\mathcal{O}(N_{\rm iter} U M^{\omega})$ operations per realization and the closed-form schemes \cite{sadek2007leakage, peel2005vector} require $\mathcal{O}(U M^{\omega})$, where $N_{\rm iter}$ is the iteration count and $2 < \omega \leq 3$ the matrix multiplication exponent \cite{cormen2022introduction}. The proposed algorithm instead trains offline, so its run-time complexity is independent of $N_{\rm iter}$. The proposed method requires 4.12~ms per channel realization, corresponding to a reduction of 98.8\% relative to WMMSE \cite{shi2011iteratively} and 86.3\% relative to the closed-form local SLNR \cite{sadek2007leakage}, with a fixed execution time rather than one varying with the iteration count.} {The CSI estimation and power allocation networks, each with two hidden layers of $64$ neurons, together take only $0.2$~ms per channel realization on a MacBook Air (M1, 8~GB RAM), less than $5\%$ of the total execution time, making the proposed method well suited for real-time deployment.}

\begin{figure}[t]
    \centering
    \includegraphics[width=0.48\textwidth]{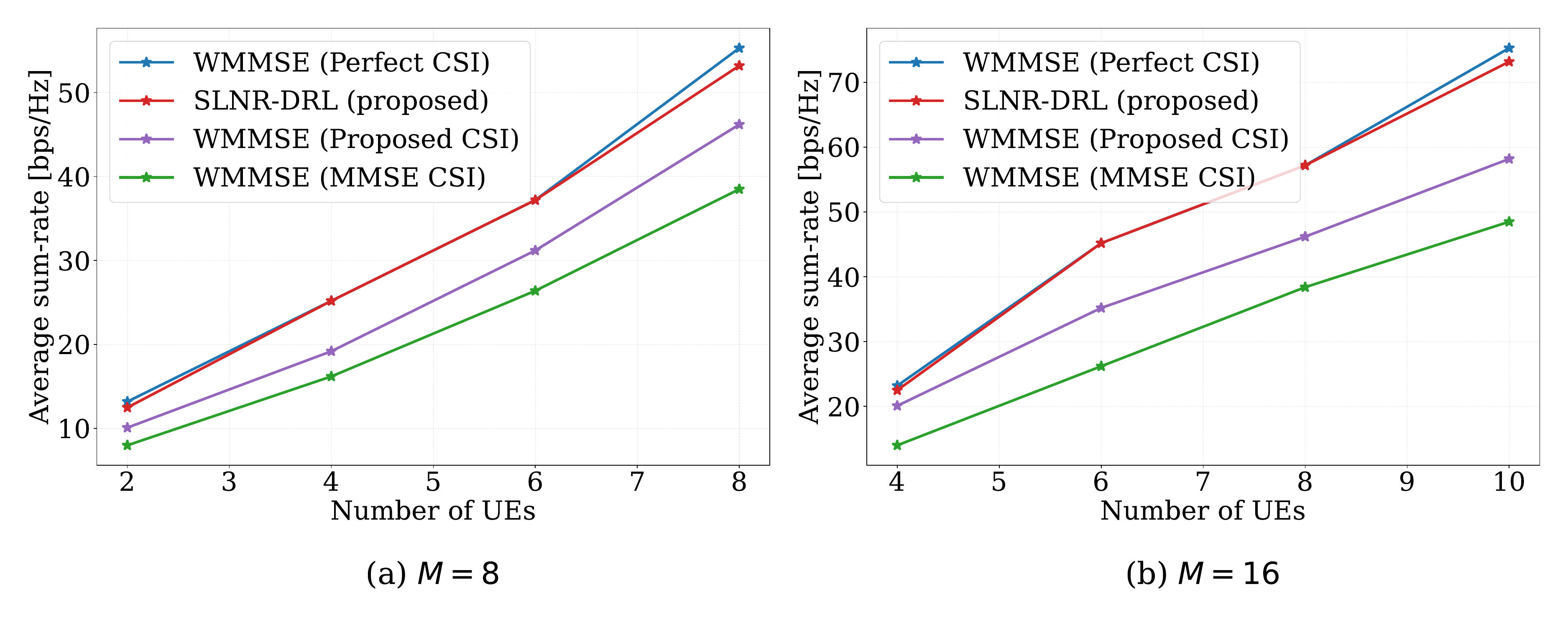}
    \caption{{Average sum-rate for different algorithms} over different $M$ and users. }
    \label{fig:cmpSNRR4}
\end{figure}

\begin{figure}[t]
    \centering
    \includegraphics[width=0.340
    \textwidth]{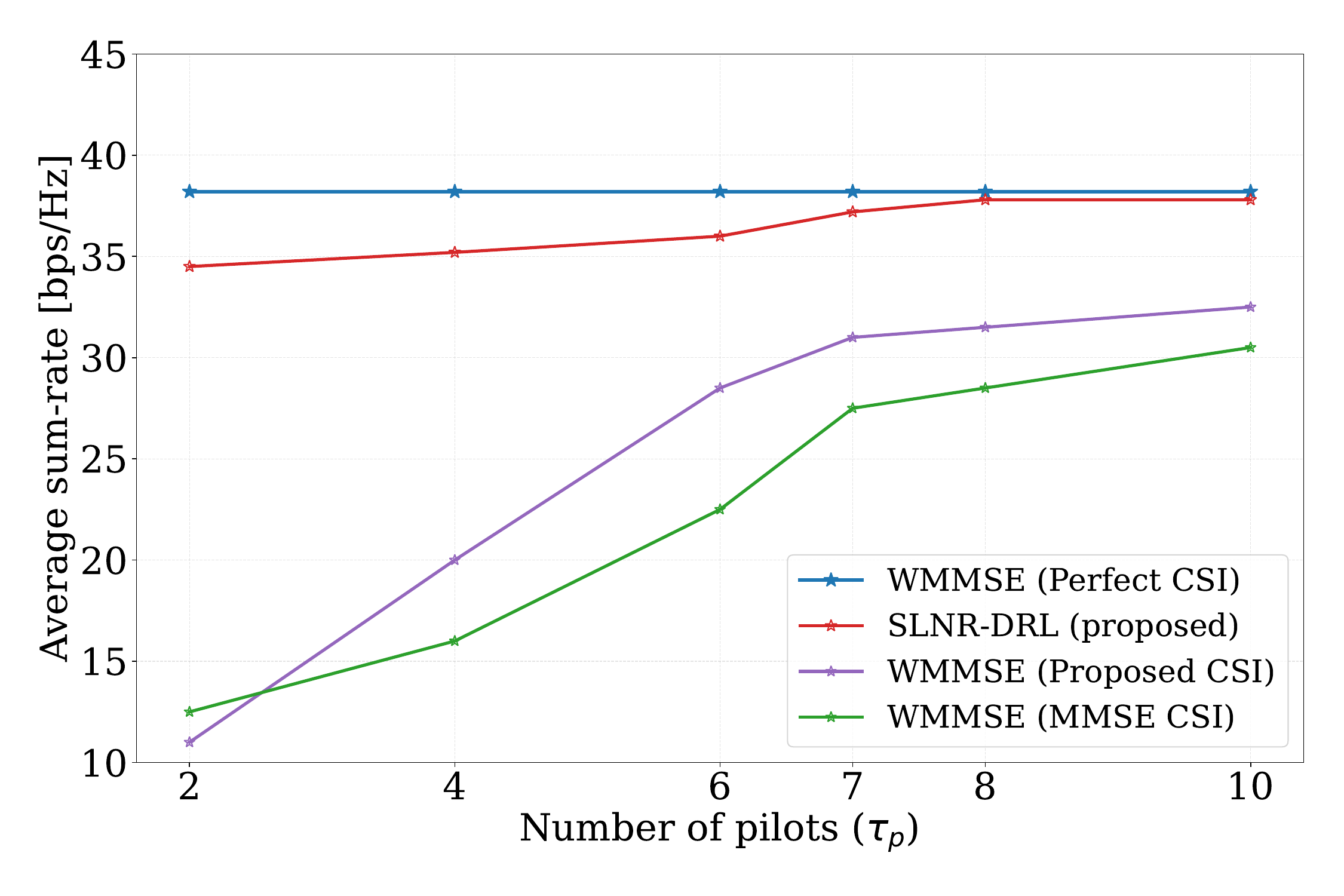}
    \caption{{Average sum-rate for different algorithms} over different number of pilots.}
    \label{fig:cmpSNRR6}
\end{figure}

\subsection{Performance under Varying UEs and Pilots}
In Fig.~\ref{fig:cmpSNRR4}, we show the average sum-rate versus the number of UEs for $M=8$ and $M=16$. For $M=8$, the proposed algorithm achieves approximately 11.5 bps/Hz with 2 UEs and 30.0 bps/Hz with 8 UEs, closely matching the performance of WMMSE with perfect CSI (13 and 31 bps/Hz, respectively). WMMSE with the proposed CSI or standard MMSE CSI attains lower rates, highlighting the performance loss due to imperfect CSI estimation. Similar trends are observed for $M=16$, where increasing the number of antennas improves the sum-rate for all methods, while the proposed algorithm consistently maintains near-optimal performance.

In Fig.~\ref{fig:cmpSNRR6}, we show the impact of different numbers of pilot symbols $\tau_p$ on the average sum-rate. The performance of all algorithms improves as the number of pilots increases. Notably, the proposed algorithm achieves 34.5–37.8 bps/Hz, approaching the WMMSE (Perfect CSI) benchmark even with fewer pilots. This near-optimal performance arises because the proposed algorithm implicitly learns inter-cell interference leakage patterns and optimizes beamforming based on the observed environment, rather than relying solely on perfect CSI estimation. The proposed algorithm significantly outperforms other benchmarks. This is expected, as with six UEs, using fewer pilots leads to non-orthogonal assignments and reduced uplink channel estimation accuracy. { Comparing the orthogonal case $\tau_p = 6$ with the contaminated case $\tau_p = 2$, the proposed algorithm loses only about $4\%$ of its sum-rate, whereas WMMSE with the proposed CSI and with MMSE CSI lose about $61\%$ and $44\%$, respectively.}

\section{Conclusions} \label{sec:Conclusions}
We have proposed a distributed DRL with SLNR-based reward for multi-cell beamforming optimization, where each BS independently learns transmission strategies using only local information. By exploiting the structure of the beamforming vector, the proposed approach jointly estimates downlink CSI and optimizes transmit power through a neural network architecture with dedicated subnetworks. To improve computational efficiency, a low-complexity dimension reduction technique was introduced to compute beamforming vectors and reward values without requiring costly large matrix inversions. The SLNR-inspired reward function based on local power measurements enables to jointly capture the desired signal power and interference leakage, enabling the algorithm to balance signal enhancement and interference mitigation. Furthermore, interference leakage evaluation was formulated as a hypothesis  problem, allowing each BS to assess and improve its interference suppression capability over time. Simulation results demonstrate that the proposed framework achieves strong performance while operating in a fully distributed manner without requiring  inter-cell signaling.  {Extending the proposed framework to account for hardware impairments
and delayed CSI feedback is a  direction for future research.}

\section*{Appendix A: Relationship Between the SLNR Surrogate and SINR-Based Sum Rate}

The theoretical motivation for employing SLNR as a 
surrogate for SINR-based sum-rate maximization can be found 
in~\cite{boukhedimi2017coordinated}. Specifically, Theorems 2 
and 3 establish deterministic equivalents for the received 
interference and generated leakage under coordinated SLNR-based 
precoding, respectively. Comparing (43)--(44) with (54)--(55) 
in~\cite{boukhedimi2017coordinated}, the deterministic 
equivalent of the aggregate leakage generated by the beam 
serving user $u$ in cell $j$ can be expressed as
\begin{equation}
    \bar L_{j,u}
    =
    \frac{1}{U_j}
    \Big(
    \sum_{\substack{i=1\\i\neq u}}^{U_j}
    \bar I_{j,i}^{\mathrm{intra}}
    +
    \sum_{\ell\neq j}\sum_{i=1}^{U_\ell}
    \bar I_{j,\ell,i}^{\mathrm{inter}}
    \Big),
\end{equation}
where $\bar I_{j,\ell,i}^{\mathrm{inter}}$ denotes the 
deterministic equivalent of the inter-cell interference 
generated by BS $j$ and received by user $i$ in cell $\ell$.
As $U_j$ increases, the contribution of the excluded user 
becomes negligible, and the aggregate leakage generated by 
individual beams within cell $j$ becomes asymptotically uniform
under the considered system assumptions.

\quad Motivated by this result, consider a statistically 
symmetric network in which the outgoing leakage is uniform 
across users and cells.
For notational simplicity, let $S_i$, $I_i$, and $L_i$ 
denote the desired signal power, received interference, 
and generated leakage associated with user $i$, 
respectively. Let $U=\sum_j U_j$ denote 
the total number of users across all cells.
 The SINR-based sum rate and the SLNR-based 
surrogate are given by
\begin{align}
   R \triangleq  R_{\mathrm{SINR}}
    &=\sum_{i=1}^{U}
    \log_2\Big(1+\frac{S_i}{I_i+\sigma^2}\Big),\\
   \tilde R \triangleq  R_{\mathrm{SLNR}}
    &=\sum_{i=1}^{U}
    \log_2\Big(\frac{S_i}{L_i+\sigma^2}\Big).
\end{align}
Their difference can be expressed exactly as
\begin{align}
    R-\tilde R
    =\sum_{i=1}^{U}
    \log_2\Big(1+\frac{1}{\gamma_i}\Big) +
    \sum_{i=1}^{U}
    \log_2\Big(\frac{L_i+\sigma^2}{I_i+\sigma^2}\Big),
    \label{eq:surrogate_gap}
\end{align}
where $\gamma_i=S_i/(I_i+\sigma^2)$ is the SINR of user $i$.
The first term characterizes the error associated with the 
logarithmic approximation, while the second characterizes 
the mismatch between the distributions of leakage and 
received interference.

\quad Since the aggregate leakage equals the aggregate 
received interference, their arithmetic means satisfy
\begin{equation}
    \bar L=\frac{1}{U}\sum_{i=1}^{U}L_i
    =\frac{1}{U}\sum_{i=1}^{U}I_i=\bar I.
\end{equation}
Under uniform leakage, i.e., $L_i=\bar L$ for all $i$, 
Jensen's inequality yields
\begin{align*}
    \sum_{i=1}^{U}\log_2(I_i+\sigma^2)
    \leq U\log_2(\bar I+\sigma^2) = \sum_{i=1}^{U}\log_2(L_i+\sigma^2).
\end{align*}
Hence, both terms in \eqref{eq:surrogate_gap} are
nonnegative, implying $ R\geq \tilde R.$
 
Thus, under uniform leakage, the proposed surrogate constitutes 
a lower bound on the SINR-based sum rate. Furthermore, when 
the received interference is also nearly uniform and the 
SINRs are sufficiently high, the two objectives approximately 
coincide. Although this result does not establish general 
monotonic equivalence, it provides a sufficient condition 
under which the surrogate closely approximates the original 
sum-rate objective.

\section*{Appendix B: Proof of Lemma~\ref{lem1}}
{With derivations similar to   \cite{boukhedimi2017coordinated}, we show that the beamforming vector for the $u$th UE served by the $\ell$th BS that {maximizes \eqref{eq:percell_max}} is given by
   $ \mathbf{f}^*_{\ell,u_\ell} = \frac{\mathbf{z}_{\ell,u_\ell}}{\|\mathbf{z}_{\ell,u_\ell}\|},$ 
where
\begin{equation}
\begin{aligned}
\mathbf z_{\ell,u_\ell}
=
\Big(
\mathbf I_M
&+
\frac{p_{\ell,u_\ell}}{N_0}
\sum_{k_\ell\in\mathcal U_\ell\setminus\{u_\ell\}}
\mathbf h_{\ell,\ell,k_\ell}\mathbf h_{\ell,\ell,k_\ell}^H
\\
&+
\frac{p_{\ell,u_\ell}}{N_0}
\sum_{j\neq \ell}\sum_{k_j\in\mathcal U_j}
\mathbf h_{j,\ell,k_j}\mathbf h_{j,\ell,k_j}^H
\Big)^{-1}\mathbf{h}_{\ell,\ell,u_\ell}.
\end{aligned}
\notag
\end{equation}

To this end, consider the optimization problem
\begin{equation}
\mathbf{f}^*_{\ell,u_\ell}
=
\arg\max_{\mathbf f_{\ell,u_\ell}}
\gamma_{\ell,u_\ell}^{\rm SLNR} ,
\quad
\text{s.t. }
\|\mathbf f_{\ell,u_\ell}\|^2=1.
\label{eq:sP_new}
\end{equation}

This can be equivalently expressed as
\begin{equation}
\mathbf{f}^*_{\ell,u_\ell}
=
\arg\max_{\mathbf f_{\ell,u_\ell}}
\frac{
\mathbf f_{\ell,u_\ell}^H
\mathbf h_{\ell,\ell,u_\ell}
\mathbf h_{\ell,\ell,u_\ell}^H
\mathbf f_{\ell,u_\ell}
}{
\mathbf f_{\ell,u_\ell}^H
\mathbf A_{\ell,u_\ell}
\mathbf f_{\ell,u_\ell}
},
\label{eq:beamforming_max_new}
\end{equation}
where
\begin{equation}
\begin{aligned}
\mathbf A_{\ell,u_\ell}
=
\mathbf I_M
&+
\frac{p_{\ell,u_\ell}}{N_0}
\sum_{k_\ell\in\mathcal U_\ell\setminus\{u_\ell\}}
\mathbf h_{\ell,\ell,k_\ell}\mathbf h_{\ell,\ell,k_\ell}^H
\\
&+
\frac{p_{\ell,u_\ell}}{N_0}
\sum_{j\neq \ell}\sum_{k_j\in\mathcal U_j}
\mathbf h_{j,\ell,k_j}\mathbf h_{j,\ell,k_j}^H.\notag
\end{aligned}
\end{equation}
The expression in \eqref{eq:beamforming_max_new} represents a ratio of two quadratic forms. Therefore, the solution to \eqref{eq:sP_new} is given by
\begin{equation}
    \mathbf{f}^*_{\ell,u_\ell} \propto 
\quad\quad\quad\hspace{-0.8cm}\text{max eigen vector}\Big[ \mathbf A_{\ell,u_\ell}^{-1}  \mathbf{h}_{\ell,\ell,u_\ell} \mathbf{h}_{\ell,\ell,u_\ell}^H\Big]
\end{equation}

Since $\text{rank}\left(\mathbf{h}_{\ell,\ell,u_\ell} \mathbf{h}_{\ell,\ell,u_\ell}^H\right) = 1$, we have
\begin{equation}
    \mathbf{f}^*_{\ell,u_\ell} \propto \mathbf A_{\ell,u_\ell}^{-1}  \mathbf{h}_{\ell,\ell,u_\ell}. 
\end{equation}
}

\section*{Appendix C: Optimal Power Allocation}\label{appendix:APPC}

The beamforming vector for the $u_\ell$th UE served by the $\ell$th BS is formulated as in \eqref{eq:slrn_beamforming}. It is constructed using the CSI feedback collected over the interval $t_0 \leq t \leq t_0 + \Delta t$. Based on the beamforming vector, the optimal power allocation is determined as follows. The transmit power for the $u_\ell$th UE served by the $\ell$th BS is discretized as
\begin{equation}
    p_{\ell,u_\ell} = n \Delta, \quad n = 0, 1, 2, \dots, P_{\ell},
\end{equation}
where $\Delta$ is the power step size (1~dB in this work). The set of feasible power allocation vectors is
\begin{equation}
    \mathcal{P} = \Big\{ \mathbf{p}_{\ell} \mid p_{\ell,u_\ell} = n \Delta, \; \sum_{u_\ell=1}^{U_\ell} p_{\ell,u_\ell} \leq P_{\ell} \Big\}.
\end{equation}

For each vector $\mathbf{p}_{\ell} \in \mathcal{P}$, the sum-rate is calculated as
\begin{equation}
    C_{\ell}(\mathbf{p}_{\ell}) = \sum_{u_\ell=1}^{U_\ell} \log_2 \left(\zeta_{\ell,u_\ell} \right).
\end{equation}

The {optimal power allocation vector} is then obtained by
\begin{equation}
    \mathbf{p}_{\ell}^{\star} = \arg \max_{\mathbf{p}_{\ell} \in \mathcal{P}} C_{\ell}(\mathbf{p}_{\ell}).
\end{equation}

	\typeout{}
	\bibliography{templateBibliography_new_v1}
	\bibliographystyle{ieeetr}

\end{document}